\documentclass[11pt,a4paper]{article}

\usepackage[margin=1in]{geometry}
\usepackage[T1]{fontenc}
\usepackage{lmodern}
\usepackage[english]{babel}
\usepackage{microtype}

\usepackage{amsmath,amssymb,amsthm}
\usepackage{mathtools}

\usepackage{algorithm}
\usepackage{algpseudocode}

\usepackage{graphicx}
\usepackage{tikz}
\usetikzlibrary{arrows.meta}
\usepackage{pdflscape}
\usepackage{booktabs}

\usepackage{xcolor}
\usepackage{comment}
\usepackage{enumitem}
\usepackage{authblk}
\usepackage{url}
\usepackage[hidelinks]{hyperref}

\newtheorem{theorem}{Theorem}[section]
\newtheorem{lemma}[theorem]{Lemma}

\theoremstyle{definition}
\newtheorem{definition}[theorem]{Definition}
\newtheorem{assumption}{Assumption}

\theoremstyle{remark}
\newtheorem{remark}[theorem]{Remark}

\newcommand{\Labels}{\{1,\ldots,\Delta\}}

\title{\textbf{An Improved Combinatorial FPT Algorithm for Stretched Periodic Temporal Graph Realisation}}

\author[1]{Efthyvoulos Drousiotis}
\author[2]{George B. Mertzios}
\author[3]{Paul G. Spirakis}
\author[1]{Alessandro Varsi}

\affil[1]{\small Department of Electrical Engineering and Electronics,
University of Liverpool, UK}

\affil[2]{\small Department of Computer Science,
Durham University, UK}

\affil[3]{\small School of Computer Science and Informatics,
University of Liverpool, UK}

\affil[ ]{\small\texttt{\{Efthyvoulos.Drousiotis, P.Spirakis, A.Varsi\}@liverpool.ac.uk}}

\affil[ ]{\small\texttt{george.mertzios@durham.ac.uk}}

\date{}

\begin{document}

\maketitle

\begin{abstract}
Stretched Periodic Temporal Graph Realisation asks whether the edges of an undirected graph can be assigned availability labels repeating with period \(\Delta\), so that the fastest temporal journey between every ordered pair of vertices satisfies a stretch bound \(\alpha\) relative to their static distance. It has been previously proved that the problem is fixed-parameter tractable with respect to the parameter $k+D+\Delta$, where $k$ and $D$ are the treewidth and the diameter of the underlying graph, respectively. This parameterised algorithm was established using Courcelle's theorem, thus the parameter dependence in the running time involves a tower of exponentials. In this paper we provide an explicit combinatorial fixed-parameter algorithm with only a doubly-exponential parameter dependency \(2^{2^{\operatorname{poly}(k,\Delta,D)}}\). More precisely, we develop an explicit and constructive dynamic program over a tree decomposition, which comprises a \textit{bottom-up} part and a \textit{top-down} part. The bottom-up part of the algorithm groups partial realisations into states using static distances and travel times to, from, and between bag vertices. The top-down part accounts for journeys through the rest of the graph to certify the global stretch constraints without enumerating all complete realisations. We prove soundness and completeness and show how to reconstruct a feasible labelling. 

\end{abstract}

\noindent\textbf{Keywords:} Temporal graphs, Graph realisation,
Fixed-parameter tractability, Treewidth.

\section{Introduction} \label{sec:introduction}

\subsection{Motivation}

Temporal graphs extend static graphs by associating availability times with their edges, so the existence and duration of a journey depend on the chronological order in which its edges can be traversed~\cite{kempe2002connectivity}. This has motivated a broad range of algorithmic questions, including the computation of shortest, fastest, and foremost temporal journeys~\cite{buixuan2003journeys,wu2014path,wu2016temporal}, and the exploration of temporal networks by walks that visit their vertices~\cite{akrida2021explorer,erlebach2023exploration}. The related problem of designing temporally connected networks while controlling their cost has also been studied~\cite{akrida2017design,klobas2024optimum}. Beyond analysing a given temporal network, these results motivate the design of edge-availability schedules that guarantee desirable temporal properties.

In a periodic temporal network, each edge of an underlying graph becomes available according to a recurring schedule. The time needed to travel along a static path depends on the order in which its edges become available~\cite{meusel2026waiting}. A natural network-design objective is therefore to assign edge-availability times so that temporal journeys remain short relative to the distances imposed by the underlying topology.

Periodic availability is a natural abstraction of transportation and communication systems whose links operate according to timetables or recurring cycles~\cite{flocchini2013exploration,meusel2025transport}. In such networks, an unfavourable sequence of availability times can introduce substantial waiting even along a short static route. A stretch constraint captures this discrepancy through a uniform requirement that scales with the underlying distance.

The main algorithmic difficulty is the global nature of this requirement. The temporal duration between two vertices may depend on edges located far from either endpoint, and the scheduling choices affecting different journeys are coupled. In particular, even if the underlying graph has small treewidth, the feasibility of an edge labelling within one part of a tree decomposition cannot generally be decided by considering that part in isolation. A faster journey may use edges outside the processed subgraph, while constraints involving vertices already removed from a bag must still be respected in the complete realisation.

Consequently, bounded treewidth does not immediately yield a small dynamic-programming state space. The number of partial edge labellings can grow with the size of the processed subgraph, even when the interface with the remainder of the graph is small. What is needed is a parameter-bounded description of the information that future extensions can actually distinguish, together with a correctness argument showing that this description retains enough information to certify every global stretch constraint.

\subsection{Related Work and Problem Definition}

Periodic temporal graph realisation has been investigated under several distance requirements. Klobas et al.~\cite{klobas2024fastest} studied the realisation of prescribed fastest-path durations, establishing hardness results and tractable cases under structural restrictions. Erlebach et al.~\cite{erlebach2024multilabel} considered a multi-label version of periodic temporal graph realisation and obtained parameterised algorithms and kernelisation results. \emph{Stretched Periodic Temporal Graph Realisation} (SPTGR) constrains temporal travel times relative to the corresponding static distances.

\begin{definition}[Problem definition] Let $G=(V,E)$ be a connected undirected graph, $\Delta\in\mathbb{Z}_{>0}$ a positive integer period, and $\alpha\geq 1$ a rational stretch factor. SPTGR asks whether there exists a labelling $\lambda:E\to\Labels$, repeated periodically, such that
\begin{equation}
  d_T(u,v)\leq\alpha\,d_G(u,v)
  \qquad\text{for every ordered pair }u,v\in V,
  \label{eq:sptgr}
\end{equation}
where $d_G(u,v)$ is the shortest-path distance in $G$, and $d_T(u,v)$ is the duration of a fastest temporal journey in the resulting temporal realisation.
\end{definition}

Mertzios et al.~\cite{mertzios2025stretch,mertzios2026stretch} introduced the bounded-stretch problem and established hardness, approximation, and parameterised complexity results. In particular, they proved that SPTGR is fixed-parameter tractable when parameterised by the treewidth $k$, static diameter $D$, and period $\Delta$. Their proof expresses the realisation conditions in counting monadic second-order logic (CMSO) and applies Courcelle-type model-checking results~\cite{courcelle1990recognizable}. Thus, it establishes a running time of the form $f(k,D,\Delta)\,|V|^{O(1)}$, leaving the parameter-dependent function $f$ unspecified. More recently, Meusel et al.~\cite{meusel2026revisiting} settled the remaining hardness case for period $\Delta=2$, establishing NP-hardness for every fixed $\Delta>1$, and investigated further properties of attainable stretch values.

The distinction between an FPT classification and an explicit parameter-dependent running-time bound is important here. Courcelle-type theorems are algorithmic, and standard quantitative MSO model-checking techniques can be used to extract explicit bounds. However, these generic bounds can involve towers of exponentials whose height depends on the quantifier structure of the logical formulation, as made precise by recent fine-grained analyses~\cite{lokshtanov2026courcelle}. Simplifying a logical formulation or exploiting problem-specific structure may yield better algorithms. Thus, the remaining question is whether the parameterised tractability of SPTGR admits a direct combinatorial explanation and a sharper, explicitly quantified upper bound.

\subsection{Contributions and Outline}

We establish an explicit and constructive fixed-parameter dynamic program for SPTGR over a tree decomposition of the underlying graph, using $2^{2^{\operatorname{poly}(k,\Delta,D)}}\,N^{O(1)}$ operations, where $N$ is the total input size in bits. The bottom-up part builds dynamic programming (DP) states representing possible labellings of a subtree, each storing static distances and temporal durations relative to the current bag in its \emph{routing summary}. The top-down part checks the global stretch condition~\eqref{eq:sptgr} for the selected constructions, accounting for journeys through the rest of the graph. Thus, the parameter dependence is at most double exponential.

The bottom-up part relies on two complementary compression results. First, for each partial realisation, we store each distinct interior-vertex profile once. Each profile records static distances to each bag vertex and temporal durations in both directions for given starting and ending times within the period. Second, within each construction layer, partial realisations with the same routing summary share a single DP state that retains all their construction records. These results bound the number of distinct states at each step solely in terms of $k$, $\Delta$, and $D$, independently of the number of vertices in the processed subtree.

The top-down part applies the same compression to the rest of the graph. For a fixed state, we prove that the construction certified for one compatible labelling of the rest passes its tests for every such labelling with the same recorded distances and travel times. Consequently, the algorithm determines whether a feasible global realisation exists without enumerating all complete edge labellings, and reconstructs a valid realisation whenever one exists.

The remainder of the paper is organised as follows. Section~\ref{sec:notation} introduces the mathematical notation used throughout. Section~\ref{sec:dynamic_program} presents the dynamic programming algorithm, beginning with an overview and followed by its individual components and the bottom-up and top-down phases. The proofs of the principal lemmas and theorems are included in the main text, while detailed proofs of some supporting results are deferred to Appendix~\ref{sec:appendix}. Finally, Section~\ref{sec:conclusion} concludes the paper and discusses directions for future work.

\section{Preliminaries}
\label{sec:notation}

Let $G=(V,E)$ be a graph with diameter $D$. We consider a rooted tree decomposition $T$ of $G$ with width $k$. A generic bag is denoted by $B_t$, its separator by $S_t=B_t\cap B_{\operatorname{parent}(t)}$, and its $i$-th child by $B_{c,i}$. We write $G[B_t]$ for the subgraph induced by $B_t$, and $G[\overline{B}_t]$ for the subgraph induced by the union of the vertices in the subtree rooted at $B_t$. We denote the static shortest-path distance between $u,v\in V$ by $d_G(u,v)$.

We study periodic temporal edge labellings with period $\Delta$, using the label set $\Labels$. A label $\lambda(uv)\in\Labels$ means that edge $uv$ is available at all times congruent to $\lambda(uv)$ modulo $\Delta$. Traversing an available edge at time $t$ means that the traveller arrives at its destination at time $t$. Successive edge traversals must occur at strictly increasing times.

For any integer time $t$, we call $t\bmod\Delta$ its \emph{phase}, where a remainder of $0$ is represented by $\Delta$. More specifically, if a traveller arrives at a vertex $u$ at time $t_{\mathrm{arr}}$, we say that they arrive with \emph{arrival phase} $\ell=t_{\mathrm{arr}}\bmod\Delta$. If the traveller arrives at $u$ with arrival phase $\ell$ and wishes to traverse an edge $uv$, they must wait until the next availability of $uv$, strictly after their arrival. Upon traversing $uv$, the traveller arrives at $v$ with new arrival phase $\lambda(uv)$.

Now consider a path $P=(v_0,v_1,\ldots,v_m)$ with $m\geq 1$. Suppose its edges are traversed as early as possible. For $j=1,\ldots,m-1$, let $W_j$ denote the waiting time at $v_j$, defined as the smallest positive difference between the traversal times of edges $v_{j-1}v_j$ and $v_jv_{j+1}$. Since the arrival phase at $v_j$ is $\lambda(v_{j-1}v_j)$, we obtain
\begin{equation}
W_j=1+\bigl((\lambda(v_jv_{j+1})-\lambda(v_{j-1}v_j)-1)\bmod\Delta\bigr)\in\{1,\ldots,\Delta\}.
\label{eq:chain-gaps}
\end{equation}
Equivalently, \eqref{eq:chain-gaps} gives $W_j=\lambda(v_jv_{j+1})-\lambda(v_{j-1}v_j)$ if $\lambda(v_jv_{j+1})>\lambda(v_{j-1}v_j)$, and $W_j=\Delta+\lambda(v_jv_{j+1})-\lambda(v_{j-1}v_j)$ otherwise. The total duration of the resulting temporal path is $d=1+\sum_{j=1}^{m-1}W_j$. These definitions of waiting time and duration follow~\cite{mertzios2025stretch}.

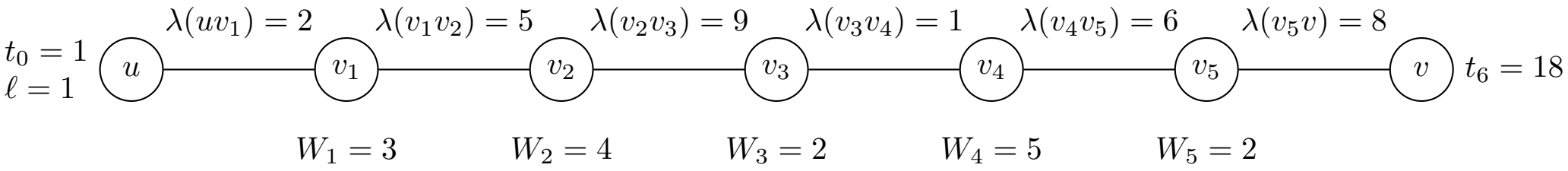
\begin{figure}[t]
\centering
\begin{tikzpicture}[
    scale=0.78,
    transform shape,
    every node/.style={font=\small},
    vertex/.style={circle, draw, inner sep=2pt, minimum size=20pt}
]

\node[vertex] (v0) at (0,0) {$u$};
\node[vertex] (v1) at (2.4,0) {$v_1$};
\node[vertex] (v2) at (4.8,0) {$v_2$};
\node[vertex] (v3) at (7.2,0) {$v_3$};
\node[vertex] (v4) at (9.6,0) {$v_4$};
\node[vertex] (v5) at (12.0,0) {$v_5$};
\node[vertex] (v6) at (14.4,0) {$v$};

\draw (v0) -- node[above=6pt] {$\lambda(uv_1)=2$} (v1);
\draw (v1) -- node[above=6pt] {$\lambda(v_1v_2)=5$} (v2);
\draw (v2) -- node[above=6pt] {$\lambda(v_2v_3)=9$} (v3);
\draw (v3) -- node[above=6pt] {$\lambda(v_3v_4)=1$} (v4);
\draw (v4) -- node[above=6pt] {$\lambda(v_4v_5)=6$} (v5);
\draw (v5) -- node[above=6pt] {$\lambda(v_5v)=8$} (v6);

\node[align=left, anchor=east] at (-0.35,0)
    {$t_0=1$\\ $\ell=1$};

\node at (2.4,-0.9) {$W_1=3$};
\node at (4.8,-0.9) {$W_2=4$};
\node at (7.2,-0.9) {$W_3=2$};
\node at (9.6,-0.9) {$W_4=5$};
\node at (12.0,-0.9) {$W_5=2$};

\node[align=left, anchor=west] at (14.75,0)
    {$t_6=18$};

\end{tikzpicture}
\caption{Example of a temporal path with period $\Delta=10$. Here $d=t_6-t_0=17$.}
\label{fig:temporal_walk}

\end{figure}

For vertices $u,v\in V$ and arrival phases $\ell,p\in\Labels$, we write $d_T^{\ell,p}(u,v)$ for the minimum elapsed duration of a temporal walk from $u$ to $v$ that starts with the traveller having arrived at $u$ at phase $\ell$ and ends with the traveller arriving at $v$ at phase $p$. For any subgraph $G^*\subseteq G$ containing $u,v$, we write $d_T^{\ell,p}(u,v;G^*)$ for the same minimum elapsed duration when temporal walks are restricted to $G^*$, with labels given by $\lambda$. We write $d_T(u,v)$ for the globally fastest temporal path duration from $u$ to $v$. We set $d_T(u,u)=0$ and allow the empty walk of elapsed duration zero from $(u,\ell)$ to itself, giving $d_T^{\ell,\ell}(u,u)=0$. Figure~\ref{fig:temporal_walk} illustrates this representation on a path.

\section{Dynamic Program}
\label{sec:dynamic_program}
The dynamic program we propose operates over a rooted tree decomposition and consists of two phases: bottom-up construction and top-down certification. During the bottom-up phase, we first generate all possible local realisations of each bag. We then construct a directed acyclic graph (DAG) of dynamic programming (DP) states, progressively combining local realisations with those of the child subtrees. Each state retains information about the fastest temporal routes within the graph portion it represents. Importantly, partial realisations that do not yet satisfy \eqref{eq:sptgr} are not rejected, since faster temporal routes may become available through other graph portions. During the top-down phase, we examine the possible global realisations represented by the DAG and certify whether they satisfy \eqref{eq:sptgr} for all vertex pairs. The algorithm stops as soon as a valid realisation is found; otherwise, it continues until all candidates have been exhausted.

\subsection{Single Bag Realization}
\label{subsec:local-generation}
For a bag $B_t$ in a tree decomposition of width at most $k$, let $E_t=E(G[B_t])$ and $e=|E_t|$. Since $G$ is simple and $|B_t|\leq k+1$, we have $e\leq\binom{k+1}{2}$. Our objective is to generate every possible local realisation, without rejecting assignments that violate the SPTGR bound within $B_t$, since a faster global journey may use edges outside the bag.

\subsubsection{Decomposing the bag into degree-2 paths}\label{subsubsec: bag_decomposition} 
We begin by fixing an ordering of the vertices and edges of $G[B_t]$ and partitioning $E_t$ into edge-disjoint degree-2 paths $P_1,\ldots,P_q$, i.e., paths in which every internal vertex has degree exactly 2 in $G[B_t]$. 

To construct these degree-2 paths, we start from each vertex of degree different from two, taking each still-unvisited incident edge in turn, and follow unvisited edges through degree-two vertices until a vertex of degree different from two is reached. If the traversal returns to its starting vertex, the resulting cycle is split at that vertex and one other vertex into two degree-2 paths. Any remaining connected component consisting entirely of degree-two vertices forms a cycle, which can similarly be split at two distinct vertices.
This decomposition takes $O(|B_t|+e)$ time, as each edge is processed a constant number of times. We call \textsc{DecomposeIntoPaths}$(G[B_t])$ the procedure that returns $P_1,\ldots,P_q$ given $G[B_t]$.

\subsubsection{Generating all realisations of each degree-2 path} \label{subsubsec: path_realisation} 
We now want to generate all possible realizations of all degree-2 paths $P_1,\dots, P_q$ in $B_t$. We first consider every duration $m\leq d\leq1+(m-1)\Delta$ a degree-2 path of $1 \leq m \leq k$ edges and $m+1$ vertices might have. 
For a fixed $d$, let $X=(X_1,\ldots,X_\Delta)$ be a vector of nonnegative integer multiplicities, where $X_i$ counts how many waiting times of a particular path are equal to $i$. A vector is admissible when:
\begin{equation}
\sum\nolimits_{i=1}^{\Delta}X_i=m-1,\qquad
1+\sum\nolimits_{i=1}^{\Delta}iX_i=d.
\label{eq:chain-partitions}
\end{equation}
However, these multiplicities do not determine the order of the traversals. We therefore generate every distinct permutation $W=(W_1,\ldots,W_{m-1})$ of the multiset specified by $X$ and consider every possible initial label $\lambda(v_0v_1)\in\Labels$. For each chosen initial label, the following edge labels are recovered successively as:
\begin{equation}
    \lambda(v_jv_{j+1}) \equiv \lambda(v_{j-1}v_j)+W_j \pmod{\Delta}, \quad \lambda(v_jv_{j+1})\in\Labels, \quad (1\leq j<m). \label{eq:recover-labels}
\end{equation}
In this way, each choice of $\lambda(v_0v_1)$ and ordered waiting-time sequence produces one path assignment. For a given multiplicity vector, there are $(m-1)!/\prod_{i=1}^{\Delta}X_i!$ distinct permutations, all of which must be considered because different orders may produce different edge labellings. We collect the resulting assignments of path $P_j$ in $\mathcal R_j$. For $m=1$, the waiting-time sequence is empty, and the $\Delta$ choices of $\lambda(v_0v_1)$ generate all single-edge assignments. We call \textsc{GeneratePath}$(P_j,\Delta)$ the procedure that generates all realizations of each degree-2 path. 

\subsubsection{Combining the degree-2 path realizations} 
Once the assignments of degree-2 paths have been generated, we enumerate every tuple in the Cartesian product $\mathcal R_1\times\cdots\times\mathcal R_q$. For each tuple, we take the union of its edge assignments to obtain a complete local realisation: $\lambda=\lambda_{P_1}\cup\cdots\cup\lambda_{P_q}$. This union is well defined because the degree-2 paths partition $E_t$.

The procedure \textsc{GenerateBag}$\{G[B_t],\Delta\}$ in Algorithm~\ref{alg:local-generation} performs all steps described in Sections \ref{subsubsec: bag_decomposition}--\ref{subsubsec: path_realisation} and then produces and emits every $\lambda$ as described in this section. 
\begin{algorithm}[t]
\caption{Generate all local realisations of $B_t$}
\label{alg:local-generation}
\begin{algorithmic}[1]
\Procedure{GenerateBag}{$G[B_t],\Delta$}
    \State $P_1,\ldots,P_q\gets
        \Call{DecomposeIntoPaths}{G[B_t]}$
    \For{$j=1,\ldots,q$} 
        \State $\mathcal R_j\gets
            \Call{GeneratePath}{P_j,\Delta}$ \Comment{See Algorithm~\ref{alg:generate-chain}}
    \EndFor 
    \State $\lambda \gets \varnothing$ 
    \For{each $(\lambda_{P_1},\ldots,\lambda_{P_q})
        \in\mathcal R_1\times\cdots\times\mathcal R_q$}
        \State $\lambda \gets \lambda \cup
        \{\lambda_{P_1}\cup\cdots\cup\lambda_{P_q}\}$
    \EndFor 
    \State \Return $\lambda$
\EndProcedure
\end{algorithmic}
\end{algorithm}


\begin{lemma}[Completeness and uniqueness of Algorithm~\ref{alg:local-generation}]
\label{lem:local-complete}
Algorithm~\ref{alg:local-generation} generates every function $\lambda:E_t\to\Labels$ exactly once. 
\end{lemma}
\begin{proof}
Consider any labelling of a degree-2 path. Its first-edge label $\lambda(v_0v_1)$ is uniquely determined, and \eqref{eq:chain-gaps} uniquely determines its ordered waiting times $W_j\in\{1,\ldots,\Delta\}$. These waiting times determine exactly one duration $d$, one multiplicity vector satisfying \eqref{eq:chain-partitions}, and one distinct permutation of its multiset. Conversely, \eqref{eq:recover-labels} reconstructs the original labelling uniquely from $\lambda(v_0v_1)$ and the ordered waiting times. Thus, every degree-2 path labelling is generated exactly once, including the single-edge case.

The Cartesian-product traversal considers every combination of degree-2 path labellings once, and their union defines a local realisation of $B_t$. This also holds for the unique empty assignment when \(e=0\). Hence, Algorithm~\ref{alg:local-generation} emits all unique realizations of $B_t$ once.  
\end{proof}

\begin{lemma}
\label{lem:local-cost}
A path of $m$ edges has exactly $\Delta^m$ assignments. A bag with $e$ edges has exactly $\Delta^e\leq\Delta^{\binom{k+1}{2}}$ local realisations. For $e>0$, counting arithmetic and comparisons on labels and counters as constant-time operations, Algorithm~\ref{alg:local-generation} runs in
\begin{equation}
O\!\left(k+e+e\Delta[1+(k-1)\Delta]k^\Delta+e\Delta^e\right)
\label{eq:bag-generation-time}
\end{equation} 
time. When complete local realisations are emitted without being retained, the working space is $O(k+e+\Delta+e\Delta^k)$; storing every complete realisation additionally requires $O(e\Delta^e)$ space. For $e=0$, the unique empty assignment is emitted after $O(|B_t|)$ preprocessing.
\end{lemma}
\begin{proof}[Proof sketch]
The full proof is in Appendix~\ref{app:local-cost} and follows a counting argument.
\end{proof}

\subsection{Bottom-up Construction Phase}
\label{subsec:bottom-up}

To compute fastest temporal paths, we first introduce the following definition. 

\begin{definition}[Extended bag]
\label{def:extended-bag}
For a bag $B_t$, we define its extended bag as
\begin{equation}
\widehat B_t=B_t\times\Labels
=\{(u,\ell):u\in B_t,\ \ell\in\Labels\},
\label{eq:extended-bag}
\end{equation}
where $(u,\ell)$ represents arriving at vertex $u$ with arrival phase $\ell$. Consequently, $|\widehat B_t|=|B_t|\Delta\leq(k+1)\Delta$. For a fixed local realisation $\lambda$, we construct a directed, weighted static graph on $\widehat B_t$. Each edge $uv\in E(G[B_t])$ gives, for every $\ell\in\Labels$, the arc $(u,\ell)\longrightarrow(v,\lambda(uv))$ with weight $w=1+((\lambda(uv)-\ell-1)\bmod\Delta)$, i.e., equal to the waiting time between arriving at $u$ with arrival phase $\ell$ and the next activation of $uv$, as defined in \eqref{eq:chain-gaps}. The analogous arcs are added for the opposite direction $v$ to $u$.
\end{definition}

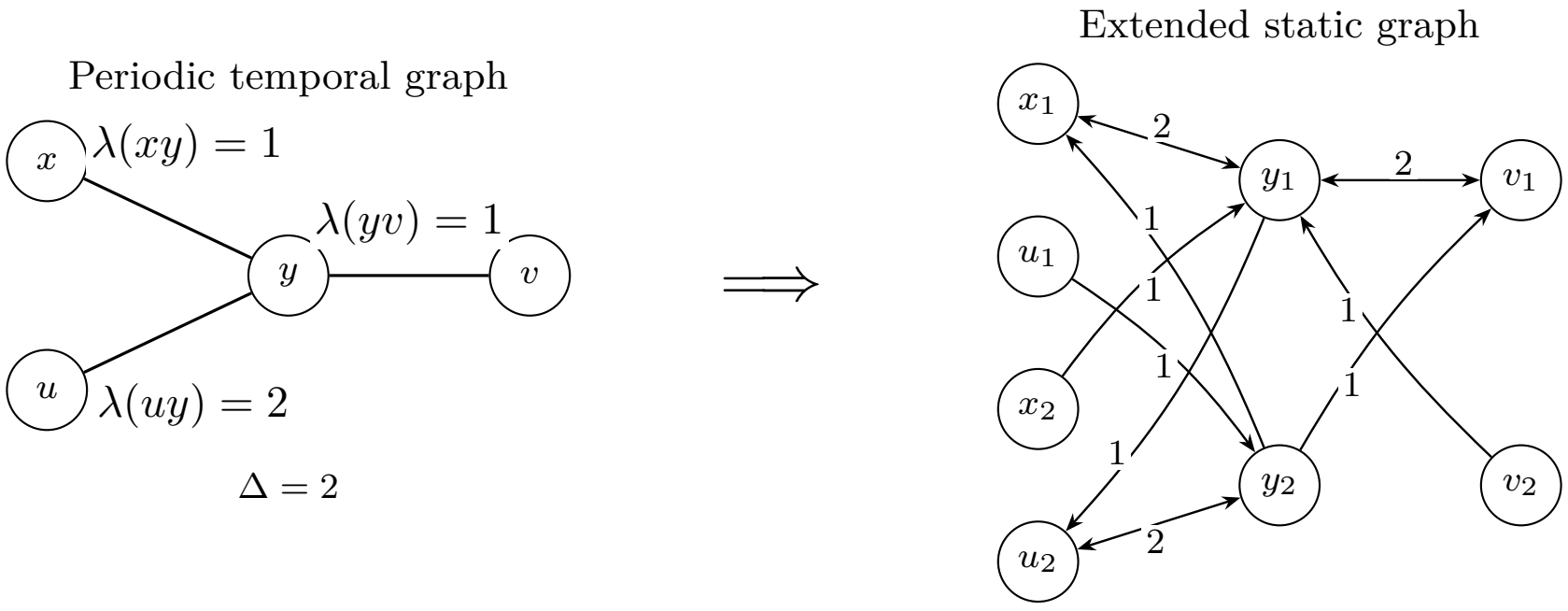
\begin{figure}[t]
\centering
\begin{tikzpicture}[
  scale=0.9,
  transform shape,
  >=Stealth,
  dot/.style={circle,draw,fill=white,minimum size=6.3mm,inner sep=0pt,font=\scriptsize},
  orig/.style={line width=.6pt},
  arc/.style={-{Stealth[length=1.3mm]},line width=.46pt},
  both/.style={{Stealth[length=1.3mm]}-{Stealth[length=1.3mm]},line width=.46pt},
  weight/.style={fill=white,inner sep=1pt,font=\scriptsize},
  edgelab/.style={fill=white,inner sep=1pt,font=\small}
]

\node[dot] (ox) at (0,0.9) {$x$};
\node[dot] (ou) at (0,-0.9) {$u$};
\node[dot] (oy) at (1.9,0) {$y$};
\node[dot] (ov) at (3.8,0) {$v$};

\draw[orig] (ox)--(oy);
\draw[orig] (ou)--(oy);
\draw[orig] (oy)--(ov);

\node[edgelab] at (1.10,1.02) {$\lambda(xy)=1$};
\node[edgelab] at (1.15,-1.02) {$\lambda(uy)=2$};
\node[edgelab] at (2.85,0.42) {$\lambda(yv)=1$};

\node[font=\footnotesize] at (1.9,1.55) {Periodic temporal graph};
\node[font=\scriptsize] at (1.9,-1.65) {$\Delta=2$};

\node[font=\Large] at (5.7,-0.1) {$\Longrightarrow$};

\node[dot] (x1) at (7.8,1.35) {$x_1$};
\node[dot] (u1) at (7.8,0.15) {$u_1$};
\node[dot] (y1) at (9.7,0.75) {$y_1$};
\node[dot] (v1) at (11.6,0.75) {$v_1$};

\node[dot] (x2) at (7.8,-1.05) {$x_2$};
\node[dot] (u2) at (7.8,-2.25) {$u_2$};
\node[dot] (y2) at (9.7,-1.65) {$y_2$};
\node[dot] (v2) at (11.6,-1.65) {$v_2$};

\node[font=\footnotesize] at (9.7,1.95) {Extended static graph};

\draw[both] (x1) -- node[weight,pos=.52,above] {$2$} (y1);
\draw[arc] (x2) to[bend left=10] node[weight,pos=.55,below] {$1$} (y1);
\draw[arc] (y2) to[bend right=10] node[weight,pos=.72,right] {$1$} (x1);

\draw[both] (u2) -- node[weight,pos=.48,below] {$2$} (y2);
\draw[arc] (u1) to[bend left=10] node[weight,pos=.45,below] {$1$} (y2);
\draw[arc] (y1) to[bend left=10] node[weight,pos=.74,left] {$1$} (u2);

\draw[both] (y1) -- node[weight,pos=.52,above] {$2$} (v1);
\draw[arc] (y2) to[bend left=8] node[weight,pos=.30,below] {$1$} (v1);
\draw[arc] (v2) to[bend left=8] node[weight,pos=.72,below] {$1$} (y1);

\end{tikzpicture}
\caption{Example of periodic temporal graph to extended static graph construction.
}
\label{fig:phase-expansion}

\end{figure}

Figure~\ref{fig:phase-expansion} illustrates an example for $\Delta=2$. The fastest temporal paths are then computed through the following supporting lemma. For a fixed realisation $T$ of $G$, let $\widehat d_G$ denote shortest-path distance in the corresponding extended weighted static graph, obtained by applying the construction above to all edges of $G$.

\begin{lemma}
\label{lem:phase-expansion}
For any ordered pair of vertices $u,v\in V$ and arrival phases $\ell,p\in\Labels$, where phase-indexed durations allow temporal walks,
\begin{equation}
d_T^{\ell,p}(u,v)=\widehat d_G\bigl((u,\ell),(v,p)\bigr),
\qquad
d_T(u,v)=\min_{\ell,p\in\Labels}\widehat d_G\bigl((u,\ell),(v,p)\bigr).
\label{eq:phase-expansion-equality}
\end{equation}
\end{lemma}
\begin{proof}[Proof sketch] See Appendix~\ref{app:phase-expansion}.
\end{proof}

Since all arc weights are positive, shortest-path closure can be computed by running Dijkstra's algorithm from every phase copy. We denote by $\operatorname{cl}_L$ the shortest-path closure truncated at $L=\lfloor\alpha D\rfloor$, replacing distances exceeding $L$ with $\infty$, since they cannot satisfy the SPTGR condition \eqref{eq:sptgr}. Throughout the remainder of this paper, truncation at $L$ is implicit in all phase-indexed temporal distances computed or stored by the algorithm, unless stated otherwise. Static distances $d_G$ remain unchanged.

\subsubsection{Description of DAG, DP States and Construction Layers} \label{subsubsec:description_of_dag}
We now describe the structure of the DAG that our algorithm will construct.

\paragraph{Routing summaries.}
\begin{definition}[Interface]\label{def:interface}
Let $B_t$ be a bag of the tree decomposition.
A labelled subgraph $G_t^*\subseteq G$ is said
to be \emph{interfaced by $B_t$} if
$B_t\subseteq V(G_t^*)$ and every path in $G$
from a vertex of $V(G_t^*)\setminus B_t$
to a vertex outside $V(G_t^*)$ passes through
a vertex in $B_t$.
\end{definition}
\begin{definition}[Routing summary]
\label{def:interior-routing-summary}
Let $G_t^*\subseteq G$ be a labelled subgraph interfaced by $B_t$. We call $\mathbf D=(\mathbf D^{\partial},\mathbf D^{\mathrm{int}})$ the routing summary of $G_t^*$, with its two components described as follows. $\mathbf D^{\partial}$ is a matrix containing $|B_t|^2\Delta^2$ phase-indexed temporal distances between vertices $u,v\in B_t$, when temporal walks are restricted to $G_t^*$:
\begin{equation}
\mathbf D^{\partial}[(u,\ell),(v,p)]
=d_T^{\ell,p}(u,v;G_t^*),
\quad u,v\in B_t,\quad \ell,p\in\Labels.
\label{eq:summary-routing-entry}
\end{equation}
$\mathbf D^{\mathrm{int}}$ is a set of profiles. Each interior vertex $x\in V(G_t^*)\setminus B_t$ has a profile $\rho(x)$ recording its static distance and temporal durations to and from each $s\in B_t$, with temporal walks restricted to $G_t^*$. Hence, $\mathbf D^{\mathrm{int}}=\{\rho(x):x\in V(G_t^*)\setminus B_t\}$, where the row $\rho(x)$ is given by:
\begin{equation}
\rho(x)=
\Bigl(
\bigl(d_G(x,s), d_T^{\ell,p}(x,s;G_t^*), d_T^{\ell,p}(s,x;G_t^*)\bigr)
\Bigr)_{s\in B_t,\;\ell,p\in\Labels}.
\label{eq:summary-interior-set}
\end{equation}
Static distances refer to the full $G$, temporal durations exceeding $\lfloor\alpha D\rfloor$ are rounded to $\infty$.
\end{definition}

\begin{definition}[Neutral routing summary]
\label{def:neutral-routing-summary}
For a bag $B_t$, the neutral routing summary $\mathbf D^0=(\mathbf D^{0,\partial},\mathbf D^{0,\mathrm{int}})$ represents an edgeless subgraph interfaced by $B_t$. Here, $\mathbf D^{0,\partial}$ is indexed by $B_t\times\Labels$, with zero diagonal and infinite off-diagonal entries, while $\mathbf D^{0,\mathrm{int}}=\varnothing$.
\end{definition}

For a local labelling $\lambda$ of $G[B_t]$, the corresponding routing summary can be computed using Dijkstra's algorithm on the extended weighted static graph, as justified by Lemma~\ref{lem:phase-expansion}. Routing summaries of larger labelled subgraphs can instead be obtained by combining two existing routing summaries through the following merge operation.

\paragraph{Merge operation.}
Let $\mathbf D_a$ and $\mathbf D_b$ be the routing summaries of $G_a$ and $G_b$, two labelled subgraphs interfaced by $B_a$ and $B_b$, respectively. $\operatorname{Merge}(\mathbf D_a,\mathbf D_b;B_t)$ computes the $\mathbf D_t$ for a labelled subgraph $G_t^*$:
\begin{equation}
    V(G_t^*)=V(G_a)\cup V(G_b)\cup B_t, \qquad E(G_t^*)=E(G_a)\cup E(G_b). \label{eq:labelled-subgraph}
\end{equation}
For this operation to be valid, we require the following assumptions.

\begin{assumption}[Compatibility]\label{ass:merge-compatibility}
Two labelled subgraphs $G_a$ and $G_b$ are compatible if their labels agree on every shared edge.
\end{assumption}

\begin{assumption}[Shared vertices] \label{ass:merge-shared-vertices}
$V(G_a)\cap V(G_b)\subseteq B_a\cap B_b.$
\end{assumption}

\begin{assumption}[Preservation of interior vertices] \label{ass:merge-interiors}
No interior vertex of either input subgraph belongs to the output bag $B_t$, that is, $(V(G_a)\setminus B_a)\cap B_t =(V(G_b)\setminus B_b)\cap B_t =\varnothing.$
\end{assumption}

\begin{assumption}[Output interface]
\label{ass:merge-output-interface}
$B_t$ is an interface of $G_t^*$
in the sense of Definition~\ref{def:interface}.
\end{assumption}

We now describe how $\operatorname{Merge}$ proceeds. Let $U=B_a\cup B_b\cup B_t$. We first extend $\mathbf D_a^{\partial}$ and $\mathbf D_b^{\partial}$ to the common index set $U\times\Labels$, assigning zero to the diagonal and infinity to off-diagonal entries involving absent phase copies. We then take their entrywise minimum, denoted by $\oplus$, and compute the shortest-path closure using Dijkstra's algorithm:
\begin{equation}
\mathbf C=\operatorname{cl}_L\bigl(\mathbf D_a^{\partial}\oplus\mathbf D_b^{\partial}\bigr),\qquad \mathbf D_t^{\partial}=\mathbf C|_{(B_t\times\Labels)^2}.
\label{eq:combined-routing-update}
\end{equation}
where $\mathbf{D}^\partial_t$ is obtained by restricting $\mathbf{C}$ to $B_t\times\Labels$. Vertices in $B_t$ absent from both input subgraphs remain isolated placeholders. We note the closure accounts for temporal walks alternating between $G_a$ and $G_b$ multiple times. 

We next compute $\mathbf D_t^{\mathrm{int}}$. For each interior vertex $x\in V(G_a)\setminus B_a$, the static and temporal entries of its profile are computed for every $s\in B_t$ and $\ell,p\in\Labels$ by:
\begin{align}
d_G(x,s) &= \min_{r\in B_a}\{d_G(x,r)+d_G(r,s)\}, \label{eq:profile-transfer-static}\\
d_T^{\ell,p}(x,s;G_t^*) &= \min_{r\in B_a,\,h\in\Labels}\left\{d_T^{\ell,h}(x,r;G_a)+\mathbf C[(r,h),(s,p)]\right\}, \label{eq:profile-transfer-forward}\\
d_T^{\ell,p}(s,x;G_t^*) &= \min_{r\in B_a,\,h\in\Labels}\left\{\mathbf C[(s,\ell),(r,h)]+d_T^{h,p}(r,x;G_a)\right\}. \label{eq:profile-transfer-reverse}
\end{align}
The same equations apply to interior vertices of $G_b$, replacing $B_a$ and $G_a$ with $B_b$ and $G_b$. Vertices in $(B_a\cup B_b)\setminus B_t$ that become interior vertices of $G_t^*$ also contribute profiles, with temporal entries obtained directly from $\mathbf C$ and static entries given by $d_G$. Isolated placeholders do not contribute interior profiles. The resulting collection constitutes $\mathbf D_t^{\mathrm{int}}$, and the operation returns $\mathbf D_t=(\mathbf D_t^{\partial},\mathbf D_t^{\mathrm{int}})$.  Algorithm~\ref{alg:merge-complete} in the appendix summarises these steps.

\begin{lemma}[Merge Exactness]\label{lem:merge-exactness}
Let $\mathbf D_a$ and $\mathbf D_b$ be the routing summaries of two labelled subgraphs $G_a$ and $G_b$, interfaced by $B_a$ and $B_b$, respectively. Under Assumptions~\ref{ass:merge-compatibility}--\ref{ass:merge-output-interface}, $\operatorname{Merge}(\mathbf D_a,\mathbf D_b;B_t)$ correctly computes the routing summary $\mathbf D_t$ of $G_t^*$ interfaced by $B_t$.
\end{lemma}
\begin{proof}[Proof sketch] Under Assumptions~\ref{ass:merge-compatibility}--\ref{ass:merge-output-interface}, every temporal walk through $G_t^*$ can be decomposed into phase-compatible subwalks in $\mathbf{D}_a^\partial$ or $\mathbf{D}_b^\partial$. Conversely, every phase-compatible sequence of shortcuts in these matrices corresponds to a valid temporal walk in $G_t^*$. These two properties establish the correctness of $\mathbf C$ and hence $\mathbf D_t^{\partial}$. For $\mathbf D_t^{\mathrm{int}}$, Definition~\ref{def:interface} ensures that every path from an input interior vertex to $B_t$ passes through its original interface, justifying the static and temporal computations using $\mathbf C$. Vertices becoming interior from an input interface have their temporal distances directly determined by $\mathbf C$. The full proof is in Appendix~\ref{app:merge-exactness}.
\end{proof}

\paragraph{Dynamic Programming States.}
The purpose of a DP state is to store the routing summary of a labelled subgraph, together with the information needed to reconstruct how it was obtained. We formalise this as follows.

\begin{definition}[DP state]\label{def:dp_state}
A DP state is a triple $\Sigma=(\mathbf D,\tau,\operatorname{type})$, where $\mathbf D=(\mathbf D^{\partial},\mathbf D^{\mathrm{int}})$ is a routing summary, $\tau$ is a collection of construction records containing pointers to either a local edge labelling $\lambda$ or a pair of routing summaries $(\mathbf D_a,\mathbf D_b)$ combined through $\operatorname{Merge}$, and $\operatorname{type}\in\{\mathrm{local},\mathrm{accumulator},\mathrm{completed}\}$ identifies the type of state.
\end{definition}

For a state $\Sigma$, we denote its routing summary and construction records by $\mathbf D_\Sigma$ and $\tau_\Sigma$, respectively. We anticipate that different pairs of routing summaries may produce the same $\mathbf D_\Sigma$. In this case, a single DP state may retain pointers to all corresponding pairs in $\tau_\Sigma$, as justified later by Lemma~\ref{lem:bottom-up-interchangeability}.

By Definition~\ref{def:dp_state}, we distinguish three types of DP states. A \emph{local state} $\Sigma_t^{\mathcal L}$ represents a labelled subgraph $G[B_t]$, interfaced by $B_t$. A \emph{completed state} $\Sigma_t^{\mathcal C}$ represents a labelled subgraph $G[\overline B_t]$, interfaced by $B_t$. Finally, an \emph{accumulator state} $\Sigma_{t,i}^{\mathcal A}$ represents the labelled subgraph obtained by incorporating the first $i$ completed child subgraphs, namely $\bigcup_{j=1}^{i}G[\overline B_{c,j}]$, interfaced by $B_t$, with any missing vertices of $B_t$ included as isolated vertices. For $i=0$, the accumulator is neutral, with routing summary $\mathbf D^0$.

\paragraph{Construction Layers.}
A construction layer is a collection of DP states of the same type associated with a bag $B_t$. The DAG is constructed one bag at a time, in children-before-parent order. For each bag $B_t$ with $\gamma\geq 0$ children, we append its local construction layer $\mathcal L_t$, followed by the accumulator layers $\mathcal A_{t,0},\ldots,\mathcal A_{t,\gamma}$, which sequentially incorporate the completed states of the children of $B_t$, and finally its completed construction layer $\mathcal C_t$. The states are connected through directed arcs to the predecessor states identified by their construction records $\tau_\Sigma$, preserving the alternative constructions of each routing summary. The following section describes how these layers are generated and connected while preserving fixed-parameter tractability.

\subsubsection{Construction of the DAG}\label{subsubsec:construction-dag}

For each bag $B_t$, we first construct its local layer $\mathcal L_t$ by generating all possible labellings $\lambda$ of $G[B_t]$ using Algorithm~\ref{alg:local-generation}. For each labelling, we compute the routing matrix $\mathbf D_{\Sigma_t^{\mathcal L}}^{\partial}$ using Dijkstra's algorithm on the corresponding extended weighted static graph, as justified by Lemma~\ref{lem:phase-expansion}. Since a local state has no interior vertices, $\mathbf D_{\Sigma_t^{\mathcal L}}^{\mathrm{int}}=\varnothing$, while $\tau_{\Sigma_t^{\mathcal L}}$ retains a pointer to $\lambda$. By Lemma~\ref{lem:local-cost}, $\mathcal L_t$ contains at most $\Delta^{\binom{k+1}{2}}$ states. 

We next construct the accumulator layers by sequentially incorporating the completed layers of the children of $B_t$. Starting from the neutral layer $\mathcal A_{t,0}$, each layer $\mathcal A_{t,i}$ is obtained by combining the states of $\mathcal A_{t,i-1}$ with those of $\mathcal C_{c,i}$, corresponding to the child $B_{c,i}$. The resulting routing summaries represent the labelled subgraphs $\bigcup_{j=1}^{i}G[\overline B_{c,j}]$, interfaced by $B_t$, and are computed using $\operatorname{Merge}$. We note that starting with a neutral accumulator layer ensures that every vertex of $B_t$ is immediately included in the represented subgraph, even if absent from the incorporated child subgraphs, as required by~\eqref{eq:labelled-subgraph}.

However, retaining every row of $\mathbf D^{\mathrm{int}}$ would make the size of a routing summary grow with the number of interior vertices, potentially depending on $n$. Hence, at the end of each \textsc{Merge}, we retain only distinct rows in $\mathbf D^{\mathrm{int}}$, as justified by the following lemma.

\begin{lemma}[Row compression]\label{lem:bottom-up-row-compression}
Let $x,z$ be interior vertices of a labelled subgraph $G_a$ interfaced by $B_a$, and $\rho(x), \rho(z)$ be their profiles in $\mathbf{D}^\mathrm{int}$. Let $y$ be any vertex beyond $B_a$ in a compatible subgraph merged with $G_a$ only through $B_a$. If $\rho(x)=\rho(z)$, then $x$ and $z$ have the same static distances and truncated phase-indexed temporal durations to and from $y$. Thus, storing either row in $\mathbf{D}^\mathrm{int}$ suffices for subsequent merges and the corresponding SPTGR tests. Letting $q=k+1$ and $L=\lfloor\alpha D\rfloor$, the number of distinct rows is bounded by
\begin{equation}
K=(D+1)^q(L+2)^{2q\Delta^2}.
\label{eq:top-down-row-count}
\end{equation}
\end{lemma}
\begin{proof}[Proof sketch] 
By Definition~\ref{def:interface}, all interior--exterior paths must cross the interface, so identical rows yield identical distances under compatible extensions. We prove \eqref{eq:top-down-row-count} through a counting argument. 
The full proof is in Appendix~\ref{app:row-compression}.
\end{proof}

As explained in Section~\ref{subsubsec:certify}, top-down certification checks the stretch constraint for two interior vertices at a local bag containing at least one of them. 
Lemma~\ref{lem:bottom-up-row-compression} bounds the size of each routing summary, but it does not prevent different combinations of states from generating the same routing summary repeatedly. Without identifying these duplicates, the number of states could grow unbounded across $n$ construction layers. The following lemma justifies identifying states with identical routing summaries.

\begin{lemma}[Interchangeability of DP states]\label{lem:bottom-up-interchangeability}
Let $\Sigma_a,\Sigma_b\in\mathcal S$ be two DP states of the same construction layer $\mathcal S$, with $\mathbf D_a=\mathbf D_b$. Then $\Sigma_a$ and $\Sigma_b$ are interchangeable in every subsequent bottom-up merge. Consequently, they may be represented by a single DP state, provided that all their construction records are retained.
\end{lemma}
\begin{proof}
Let $\mathbf D_c$ be the routing summary of a state $\Sigma_c$ subsequently merged with either state. Since $\mathbf D_a=\mathbf D_b$, their duration-one entries determine identical labels on all potentially shared edges, so $\Sigma_a$ is compatible with $\Sigma_c$ if and only if $\Sigma_b$ is. Moreover, $\operatorname{Merge}(\mathbf D_a,\mathbf D_c;B_t)=\operatorname{Merge}(\mathbf D_b,\mathbf D_c;B_t)$ for any valid output bag $B_t$, proving interchangeability.
\end{proof}

Consequently, whenever two or more DP states in the same construction layer have identical routing summaries, we retain a single state $\Sigma$ with that summary and collect in $\tau_\Sigma$ the pointers to all pairs of input routing summaries that produced it. This preserves every alternative construction while avoiding duplicate states.

We call $\operatorname{MergeLayers}$ the procedure that examines all compatible pairs of states from two construction layers, uses $\operatorname{Merge}$ to compute their routing summaries and remove duplicate rows from $\mathbf D^{\mathrm{int}}$, and applies Lemma~\ref{lem:bottom-up-interchangeability} to identify states with identical routing summaries while updating their construction records. Thus, for $i=1,\ldots,\gamma$, the accumulator layers are constructed as $\mathcal A_{t,i}=\operatorname{MergeLayers}(\mathcal A_{t,i-1},\mathcal C_{c,i};B_t)$. 

Finally, the completed construction layer is obtained by merging the last accumulator layer with the local layer, giving $\mathcal C_t=\operatorname{MergeLayers}(\mathcal A_{t,\gamma},\mathcal L_t;B_t)$. 

\begin{remark}\label{rem:bottom-up-output-interface}
Assumptions~\ref{ass:merge-compatibility}--\ref{ass:merge-output-interface} hold at every bottom-up merge.  Assumption~\ref{ass:merge-compatibility} is enforced by construction. The accumulator keeps the father's bag $B_t$ as its interface throughout. By running intersection, vertices shared with a child lie in both interfaces, and no child interior belongs to $B_t$ (Assumptions~\ref{ass:merge-shared-vertices}--\ref{ass:merge-interiors}). If a vertex $x\notin B_t$ of a processed child subtree also occurred outside that subtree, running intersection would force $x\in B_t$. Hence every bag covering an edge $xy$ lies in that subtree, so every neighbour of $x$ is in the accumulator (Assumption~\ref{ass:merge-output-interface}). In the final accumulator--local merge,
Assumptions~\ref{ass:merge-shared-vertices}--\ref{ass:merge-output-interface}
hold trivially, since $B_t$ is the common input and output interface
and the local state has vertex set $B_t$.
\end{remark}

\begin{figure}[t]
\centering
\begin{tikzpicture}[
  scale=0.80,
  transform shape,
  >=Stealth,
  bag/.style={
    draw=black!65,rounded corners=2pt,fill=white,
    minimum width=0.95cm,minimum height=0.52cm,
    font=\footnotesize
  },
  layer/.style={
    draw=black!55,rounded corners=2pt,fill=white,
    minimum width=1.35cm,minimum height=0.47cm,
    font=\footnotesize,inner sep=2pt
  },
  comp/.style={layer,fill=blue!9,draw=blue!60},
  acc/.style={layer,fill=green!8,draw=green!50!black},
  loc/.style={layer,fill=orange!10,draw=orange!70!black},
  neutral/.style={layer,fill=gray!9,draw=gray!65},
  merge/.style={
    -{Stealth[length=1.35mm]},semithick,black!75
  },
  tree/.style={semithick,black!65}
]

\node[font=\small\bfseries] at (-0.15,0.75)
  {Tree decomposition};

\node[bag] (B6) at (0,0) {$B_6$};
\node[bag] (B3) at (-1.3,-2.49) {$B_3$};
\node[bag] (B4) at (0,-2.49) {$B_4$};
\node[bag] (B5) at (1.3,-2.49) {$B_5$};
\node[bag] (B1) at (-2,-5.85) {$B_1$};
\node[bag] (B2) at (-0.65,-5.85) {$B_2$};

\foreach \x in {B3,B4,B5}
  {\draw[tree] (B6) -- (\x);}
\draw[tree] (B3) -- (B1);
\draw[tree] (B3) -- (B2);

\node[font=\small\bfseries,anchor=west,inner sep=0pt]
  at (3.60,0.75) {DAG};

\node[anchor=east,inner sep=0pt,font=\footnotesize]
  (legend) at (12.10,0.75) {
  \tikz[baseline=-0.5ex]{
    \draw[fill=orange!10,draw=orange!70!black]
      (0,0) rectangle (0.28,0.12);
  }\,local\quad
  \tikz[baseline=-0.5ex]{
    \draw[fill=green!8,draw=green!50!black]
      (0,0) rectangle (0.28,0.12);
  }\,accumulator\quad
  \tikz[baseline=-0.5ex]{
    \draw[fill=blue!9,draw=blue!60]
      (0,0) rectangle (0.28,0.12);
  }\,completed\quad
  \tikz[baseline=-0.5ex]{
    \draw[fill=gray!9,draw=gray!65]
      (0,0) rectangle (0.28,0.12);
  }\,neutral
};

\node[comp] (C6) at (5.30,0.00)
  {$\mathcal C_6$};
\node[acc] (A63) at (5.30,-0.90)
  {$\mathcal A_{6,3}$};
\node[acc] (A62) at (5.30,-1.80)
  {$\mathcal A_{6,2}$};
\node[acc] (A61) at (5.30,-2.70)
  {$\mathcal A_{6,1}$};
\node[neutral] (A60) at (5.30,-3.60)
  {$\mathcal A_{6,0}$};

\node[loc] (L6) at (7.20,-0.45)
  {$\mathcal L_6$};
\node[comp] (C5) at (7.20,-1.35)
  {$\mathcal C_5$};
\node[comp] (C4) at (7.20,-2.25)
  {$\mathcal C_4$};
\node[comp] (C3) at (7.20,-3.15)
  {$\mathcal C_3$};

\coordinate (J6) at (5.30,-0.45);

\draw[semithick,black!75] (C6.south) -- (J6);
\draw[semithick,black!75] (J6) -- (A63.north);
\draw[semithick,black!75] (J6) -- (L6.west);
\fill[black] (J6) circle (1.2pt);

\coordinate (J65) at (5.30,-1.35);

\draw[semithick,black!75] (A63.south) -- (J65);
\draw[semithick,black!75] (J65) -- (A62.north);
\draw[semithick,black!75] (J65) -- (C5.west);
\fill[black] (J65) circle (1.2pt);

\coordinate (J64) at (5.30,-2.25);

\draw[semithick,black!75] (A62.south) -- (J64);
\draw[semithick,black!75] (J64) -- (A61.north);
\draw[semithick,black!75] (J64) -- (C4.west);
\fill[black] (J64) circle (1.2pt);

\coordinate (J63) at (5.30,-3.15);

\draw[semithick,black!75] (A61.south) -- (J63);
\draw[semithick,black!75] (J63) -- (A60.north);
\draw[semithick,black!75] (J63) -- (C3.west);
\fill[black] (J63) circle (1.2pt);

\node[loc] (L5) at (9.10,-1.35)
  {$\mathcal L_5$};
\node[loc] (L4) at (9.10,-2.25)
  {$\mathcal L_4$};

\draw[semithick,black!75] (C5.east) -- (L5.west);
\draw[semithick,black!75] (C4.east) -- (L4.west);

\node[acc] (A32) at (7.20,-4.05)
  {$\mathcal A_{3,2}$};
\node[acc] (A31) at (7.20,-4.95)
  {$\mathcal A_{3,1}$};
\node[neutral] (A30) at (7.20,-5.85)
  {$\mathcal A_{3,0}$};

\node[loc] (L3) at (9.10,-3.60)
  {$\mathcal L_3$};
\node[comp] (C2) at (9.10,-4.50)
  {$\mathcal C_2$};
\node[comp] (C1) at (9.10,-5.40)
  {$\mathcal C_1$};

\coordinate (J3) at (7.20,-3.60);

\draw[semithick,black!75] (C3.south) -- (J3);
\draw[semithick,black!75] (J3) -- (A32.north);
\draw[semithick,black!75] (J3) -- (L3.west);
\fill[black] (J3) circle (1.2pt);

\coordinate (J32) at (7.20,-4.50);

\draw[semithick,black!75] (A32.south) -- (J32);
\draw[semithick,black!75] (J32) -- (A31.north);
\draw[semithick,black!75] (J32) -- (C2.west);
\fill[black] (J32) circle (1.2pt);

\coordinate (J31) at (7.20,-5.40);

\draw[semithick,black!75] (A31.south) -- (J31);
\draw[semithick,black!75] (J31) -- (A30.north);
\draw[semithick,black!75] (J31) -- (C1.west);
\fill[black] (J31) circle (1.2pt);

\node[loc] (L2) at (11.00,-4.50)
  {$\mathcal L_2$};
\node[loc] (L1) at (11.00,-5.40)
  {$\mathcal L_1$};

\draw[semithick,black!75] (C2.east) -- (L2.west);
\draw[semithick,black!75] (C1.east) -- (L1.west);

\draw[-{Stealth[length=2mm]},thick,black!75]
  (4.475,-5.85) -- (4.475,0.00);

\node[rotate=90,font=\small\bfseries]
  at (4.20,-2.925) {Bottom-up};

\draw[-{Stealth[length=2mm]},thick,black!75]
  (11.825,0.00) -- (11.825,-5.85);

\node[rotate=-90,font=\small\bfseries]
  at (12.10,-2.925) {Top-down};

\end{tikzpicture}
\caption{Six-bag tree decomposition and schematic construction layers of the bottom-up DAG. Each fork indicates the two input layers of a merge, with arrows directed towards the inputs. 
}
\label{fig:six-bag-complete-dag}

\end{figure}
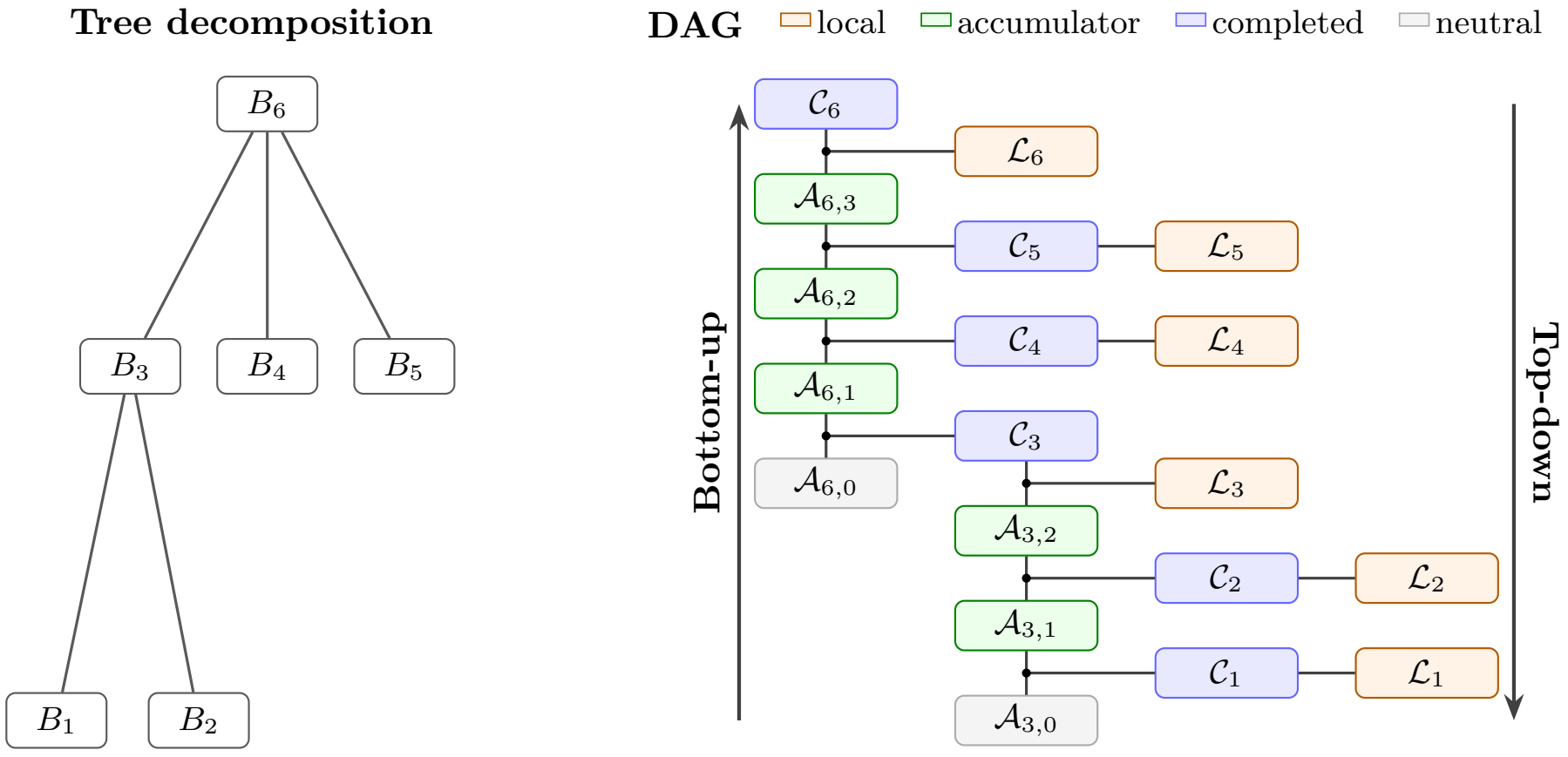

Algorithm~\ref{alg:bottom-up-dag} constructs $\mathcal{L}_t$, all $\mathcal{A}_{t,i}$ and $\mathcal{C}_t$ for each $B_t$ in a children-before-parent order. It builds the DAG by retaining the local, accumulator, and completed construction layers and their states, with directed arcs from each resulting state to the input states identified by its construction records $\tau$. Figure~\ref{fig:six-bag-complete-dag} illustrates an example. We conclude this section by proving the DAG construction is FPT and correct through the following lemmas.

\begin{algorithm}[ht!]
\caption{Bottom-up construction of the compressed DAG}
\label{alg:bottom-up-dag}
\begin{algorithmic}[1]
\Procedure{BuildDAG}{rooted tree decomposition $T$}
    \State DAG $\gets \varnothing$
    \For{each bag $B_t$, with children processed before their father}
        \State $\mathcal L_t\gets\varnothing$
        \For{each local labelling $\lambda$ emitted by $\Call{GenerateBag}{G[B_t],\Delta}$}
            \State Construct the phase-expanded arcs of the local realisation
            \State $\mathcal L_t\gets\mathcal L_t\cup\{((\operatorname{cl}_L(\text{local arcs}),\varnothing),\{\lambda\},\mathrm{local})\}$
        \EndFor
        \State Append all $\Sigma_t^{\mathcal L}\in\mathcal L_t$ to DAG
        \State $\mathcal A_{t,0}\gets\{\text{neutral accumulator on }B_t\}$
        \For{$B_{c,i}$ (child of $B_t$) with $i=1,\dots,\gamma$}
            \State $\mathcal A_{t,i}\gets\Call{MergeLayers}{\mathcal A_{t,i-1},\mathcal C_{c,i};B_t}$
            \State Connect all $\Sigma_{t,i}^{\mathcal A}\in\mathcal A_{t,i}$ to DAG through their $\tau_{\Sigma_{t,i}^{\mathcal A}}$
        \EndFor
        \State $\mathcal C_t\gets\Call{MergeLayers}{\mathcal A_{t,\gamma},\mathcal L_t;B_t}$
        \State Connect all $\Sigma_t^{\mathcal C}\in\mathcal C_t$ to DAG through their $\tau_{\Sigma_t^{\mathcal C}}$
    \EndFor
    \State \Return $\mathcal C_n$
\EndProcedure
\end{algorithmic}
\end{algorithm}

\begin{lemma}
\label{lem:bottom-up-state-bound}
At any construction layer, there are at most $F(k,\Delta,D,\alpha)=2^K(L+2)^{q^2\Delta^2}$
distinct states. Algorithm~\ref{alg:bottom-up-dag}
takes
\begin{equation}
    O\!\left(n[\Delta^{\binom q2}(1+F)+F^2]
    (K+q+1)[q^3\Delta^3+
    q^2\Delta^2\log(F+1)]\right)
    \label{eq:bottom-up-dag-time}
\end{equation}
time for $F=F(k,\Delta,D,\alpha)$, apart from the preprocessing and local-enumeration
cost of Lemma~\ref{lem:local-cost}. The total number of states and construction records in the DAG is at most
\begin{equation}
    R=O\!\left(n[\Delta^{\binom q2}(1+F)+F^2]\right).
    \label{eq:bottom-up-dag-size}
\end{equation}
\end{lemma}
\begin{proof}[Proof sketch] We first prove $F=2^K(L+2)^{q^2\Delta^2}$ through a counting argument. Then, the key observation is that merging two layers of at most $F$ states examines at most $F^2$ candidate pairs, but Lemma~\ref{lem:bottom-up-interchangeability} reduces the resulting layer to at most $F$ distinct states. Thus, the number of states per layer remains constant with $n$. The full proof is in Appendix~\ref{app:bottom-up-state-bound}.
\end{proof}

\begin{lemma}[Correctness of Algorithm~\ref{alg:bottom-up-dag}]\label{lem:bottom-up-correctness}
Algorithm~\ref{alg:bottom-up-dag} generates a DAG representing every compatible global realisation of $G$, without introducing any incompatible realisations. Moreover, every state stores the exact routing summary of the partial realisations it represents.
\end{lemma}

\begin{proof}
By Lemma~\ref{lem:local-complete}, all possible local realisations of each bag are generated, and hence all local states are considered. Their routing summaries are exact by Lemma~\ref{lem:phase-expansion}. At each subsequent construction layer, \textsc{MergeLayers} examines the Cartesian product of its input state collections, generating every compatible combination while rejecting incompatible ones. Lemma~\ref{lem:merge-exactness} guarantees that the resulting routing summaries are exact.

Although Lemma~\ref{lem:bottom-up-interchangeability} allows states with identical routing summaries to be identified, these states have the same compatibility with every subsequently merged state. Furthermore, retaining all alternative construction records in $\tau$ preserves every compatible combination of the underlying realisations. Therefore, no compatible partial realisation is lost during compression. Repeating this argument over all construction layers establishes the claim.
\end{proof}

\subsection{Top-down Certification Phase}
\label{subsec:top-down}

The top-down phase certifies these realisations by examining their local states. For each local state $\Sigma_t^{\mathcal L}$ at bag $B_t$, we check~\eqref{eq:sptgr} for every ordered pair of distinct vertices of $B_t$, and between vertices of $B_t$ and all vertices outside the bag, in both directions. Since every vertex belongs to at least one bag, these tests collectively cover every ordered pair of distinct vertices in $G$.

However, the bottom-up routing summary $\mathbf D_\Sigma$ contains temporal distances restricted to the labelled subgraph represented by $\Sigma$, whereas globally fastest temporal routes may leave that subgraph and return. For a routing summary $\mathbf D=(\mathbf D^{\partial},\mathbf D^{\mathrm{int}})$ of a labelled subgraph $G_t^*$ interfaced by $B_t$, we therefore consider its counterpart $\mathbf M=(\mathbf M^{\partial},\mathbf M^{\mathrm{int}})$, which is the routing summary of the complementary labelled portion of the selected realisation, also interfaced by $B_t$. For brevity, we refer to $\mathbf M$ as the \emph{exterior routing summary}.

The exterior graph $G_{\mathrm{ext}}(\Sigma)$ depends on the type of state. Let $\mathcal T_t$ denote the set of bag indices in the subtree rooted at $B_t$, and let $G_t^\uparrow=\bigcup_{s\notin\mathcal T_t}G[B_s]$ denote the graph outside this subtree. For a completed state $\Sigma_t^{\mathcal C}\in\mathcal C_t$, the exterior is simply $G_t^\uparrow$. For an accumulator state $\Sigma_{t,i}^{\mathcal A}\in\mathcal A_{t,i}$, obtained after incorporating the first $i$ children of $B_t$, the exterior is $G_t^\uparrow\cup G[B_t]\cup\bigcup_{j=i+1}^{\gamma}G[\overline B_{c,j}]$, where $B_{c,1},\ldots,B_{c,\gamma}$ are the children of $B_t$ in their processing order. Finally, for a local state $\Sigma_t^{\mathcal L}\in\mathcal L_t$, the exterior is $G_t^\uparrow\cup\bigcup_{j=1}^{\gamma}G[\overline B_{c,j}]$. All graph portions carry their selected temporal labels, and shared physical vertices and edges are identified, with matching labels ensured by compatibility. In each case, we add any missing vertices of the state's
interface bag to $G_{\mathrm{ext}}(\Sigma)$ as isolated vertices.

Unlike $\mathbf D_\Sigma$, the exterior summary $\mathbf M$ is not permanently stored in a DAG state. It is supplied during certification and depends on the selected construction outside that state. Consequently, the same state may be visited under different exterior summaries.

\subsubsection{\textsc{Certify} Procedure} \label{subsubsec:certify}
We now describe how the certification procedure works. We start from each $\Sigma_n^{\mathcal C}\in\mathcal C_n$ of the root bag $B_n$. Since the root has no exterior edges, its initial summary $\mathbf M_0$ is neutral.

Consider a state $\Sigma$ with incoming exterior $\mathbf M$ and a $\tau_\Sigma$ pointing to the routing summaries of two states $\Sigma_a$ and $\Sigma_b$. The exterior of $\Sigma_a$ is the union of the exterior of $\Sigma$ and the portion represented by its sibling $\Sigma_b$; the reverse holds for $\Sigma_b$. Since $\mathbf M$ has the same structure as $\mathbf D$, then $\mathbf M_a=\operatorname{Merge}(\mathbf M,\mathbf D_{\Sigma_b};B_a)$ and $\mathbf M_b=\operatorname{Merge}(\mathbf M,\mathbf D_{\Sigma_a};B_b)$, 
where $B_a$ and $B_b$ are the respective interfaces of the receiving states.

\begin{remark}
Assumptions~\ref{ass:merge-compatibility}--\ref{ass:merge-output-interface} hold for every top-down merge. Compatibility holds by construction. To compute the exterior of $\Sigma_a$, we merge the incoming exterior with $\mathbf D_{\Sigma_b}$ at $B_a$, and symmetrically for $\Sigma_b$ at $B_b$. These are the father's and child's bags for an accumulator--child record, and both are $B_t$ for an accumulator--local record. The running-intersection and edge-coverage arguments of Remark~\ref{rem:bottom-up-output-interface} apply to the whole branches forming each state's exterior, establishing Assumptions~\ref{ass:merge-shared-vertices}--\ref{ass:merge-output-interface}.
\end{remark}

The rows of $\mathbf M^{\mathrm{int}}$, just like those of $\mathbf D^{\mathrm{int}}$, obey the same compression mechanism established by Lemma~\ref{lem:bottom-up-row-compression}. Consequently, retaining only distinct rows preserves the routing information required for certification and all subsequent exterior summaries.

For each binary construction record pointing to the routing summaries of $\Sigma_a$ and $\Sigma_b$, both input states must be certified under their respective exterior summaries. The record therefore succeeds if and only if $\textsc{Certify}(\Sigma_a,\mathbf M_a)\land\textsc{Certify}(\Sigma_b,\mathbf M_b)$ is True.

The recursion follows the construction records until it reaches a local state $\Sigma_t^{\mathcal L}$ with its exterior summary $\mathbf M_t^{\mathcal L}$. Since $\Sigma_t^{\mathcal L}$ and $\mathbf M_t^{\mathcal L}$ together cover the selected global realisation, we perform one final merge: $\mathbf D_{\mathrm{global}}=\operatorname{Merge}(\mathbf M_t^{\mathcal L},\mathbf D_{\Sigma_t^{\mathcal L}};B_t)$.

By Lemma~\ref{lem:merge-exactness}, this gives the exact global routing summary for $B_t$. For each ordered pair of distinct bag vertices, we test~\eqref{eq:sptgr} by minimising the corresponding entries of $\mathbf D_{\mathrm{global}}^{\partial}$ over $\ell,p\in\Labels$. For each $u\in B_t$ and each distinct profile in $\mathbf D_{\mathrm{global}}^{\mathrm{int}}$, we test both directions using the profile's static distance to $u$ and the minimum over phases in each direction. These tests cover every vertex with that profile.

For a fixed compatible selection of construction records inducing a temporal realisation $T$, unfolding the recursive certification calls gives the conjunction of all local SPTGR tests:
\begin{equation}
\bigwedge_{t=1}^{n}\bigwedge_{u\in B_t}\bigwedge_{v\in V(G)\setminus\{u\}}\left[d_T(u,v)\leq\alpha d_G(u,v)\right].
\label{eq:global-certification}
\end{equation}
Since every vertex belongs to at least one bag and since Lemma~\ref{lem:bottom-up-row-compression} applies equally to exterior rows, these tests cover every ordered pair of distinct vertices in $G$ without having to examine all $O(|V|^2)$ pairs. Certification returns True if and only if this conjunction holds for at least one compatible selection of construction records.

The first successful call to \textsc{Certify} for a completed root state returns True, identifying a feasible global realisation. If every completed root state returns False, no feasible SPTGR realisation exists. Since each successful decision stores its corresponding construction record, the realisation can be reconstructed by backtracking through these records and collecting the local edge labellings. Compatibility guarantees their consistency, and since one $\lambda$ is selected per bag, reconstruction takes $O(nq^2)$ time.

If \textsc{Certify} reaches the same pair $(\Sigma, \mathbf M)$, it can reuse the memoised decision and, if True, the corresponding construction, as justified by the following lemma.
\begin{lemma}\label{lem:certification-invariant}
Let $\lambda_{\mathbf M}$ be any compatible exterior labelling of $\Sigma$ with routing summary $\mathbf M$. Then \textsc{Certify}$(\Sigma,\mathbf M)$ succeeds if and only if some construction represented by $\Sigma$ induces a labelling $\lambda_\Sigma$ such that all local tests of that construction hold under $\lambda_{\mathbf M}\cup\lambda_\Sigma$. On success, the construction recovered from the stored records satisfies this condition for every such $\lambda_{\mathbf M}$.
\end{lemma}
\begin{proof}[Proof sketch]
    See Appendix \ref{app:certify-witness}.
\end{proof}

Algorithm~\ref{alg:top-down-certification} summarises \textsc{Certify}, and Lemma~\ref{lem:top-down-cost} analyses its time complexity.

\begin{algorithm}[t]
\caption{Top-down certification of the compressed DAG}
\label{alg:top-down-certification}
\begin{algorithmic}[1]
\Procedure{Certify}{$\Sigma,\mathbf M$}
    \If{a decision for $(\Sigma,\mathbf M)$ is stored}
        \State \Return the stored decision
        \Comment{Memoisation}
    \EndIf
    \For{each construction record $\rho\in\tau_\Sigma$}
        \If{$\rho$ is neutral}
            \State $\mathrm{valid}\gets\mathrm{True}$
        \ElsIf{$\rho$ is local}
            \State $\mathbf D_{\mathrm{global}}\gets\Call{Merge}{\mathbf M,\mathbf D_\Sigma;B_t}$
            \State $d_T(u,v)\gets$ minimum over all phases of the corresponding entries in $\mathbf D_{\mathrm{global}}$
            \State $\mathrm{valid}\gets d_T(u,v)\leq\alpha d_G(u,v)$ for all required ordered pairs $(u,v)$
        \Else
            \State Let $\Sigma_a,\Sigma_b$ be the input states identified by $\rho$
            \State $\mathbf M_a\gets\Call{Merge}{\mathbf M,\mathbf D_{\Sigma_b};B_a}$
            \State $\mathbf M_b\gets\Call{Merge}{\mathbf M,\mathbf D_{\Sigma_a};B_b}$
            \State $\mathrm{valid}\gets\Call{Certify}{\Sigma_a,\mathbf M_a}\land\Call{Certify}{\Sigma_b,\mathbf M_b}$
        \EndIf
        \If{$\mathrm{valid}$}
            \State Store True and $\rho$ for $(\Sigma,\mathbf M)$
            \If{$\rho$ is binary}
                \State Store references to $(\Sigma_a,\mathbf M_a)$ and $(\Sigma_b,\mathbf M_b)$
            \EndIf
            \State \Return True
            \Comment{One successful record suffices}
        \EndIf
    \EndFor
    \State Store False for $(\Sigma,\mathbf M)$
    \State \Return False
    \Comment{All alternatives failed}
\EndProcedure
\end{algorithmic}
\end{algorithm}

\begin{lemma}
\label{lem:top-down-signature-count}
\label{lem:top-down-cost}
For each DP state $\Sigma$, at most $F=2^K(L+2)^{q^2\Delta^2}$ distinct exterior summaries can occur. If the DAG contains $R$ states and construction records, Algorithm~\ref{alg:top-down-certification} runs in
\begin{equation}
O\!\left(RF(K+q+1)\left[q^3\Delta^3+q^2\Delta^2\log(F+1)\right]\right).
\label{eq:top-down-total-time}
\end{equation}
\end{lemma}
\begin{proof}[Proof sketch] The result follows from Lemmas~\ref{lem:bottom-up-row-compression} and~\ref{lem:bottom-up-state-bound} by an analogous counting and complexity argument. The full proof is in Appendix~\ref{app:top-down-cost}.
\end{proof}

\begin{algorithm}[t]
\caption{SPTGR realisation}
\label{alg:sptgr}
\begin{algorithmic}[1]
\Procedure{SPTGR}{$G,\Delta,\alpha$}
    \If{$\alpha>\Delta$}
        \State \Return $\lambda$, where $\lambda(uv)\sim U(\Labels)$ for all $uv\in E(G)$
    \EndIf
    \State $T\gets\Call{TreeDecomposition}{G}$
    \State $\mathcal C_n\gets\Call{BuildDAG}{T}$
    \State $\Sigma^*\gets$ first $\Sigma\in\mathcal C_n$
    for which $\Call{Certify}{\Sigma,\mathbf M_0}=\mathrm{True}$
    \If{$\Sigma^*$ exists}
        \State \Return $\Call{Reconstruct}{\Sigma^*,\mathbf M_0}$
    \EndIf
    \State \Return $\bot$
\EndProcedure
\end{algorithmic}
\end{algorithm}

\subsection{Explicit Stretched Periodic Temporal Graph Realisation Algorithm} \label{subsec:final}
As shown in~\cite{mertzios2025stretch}, we may assume $\alpha\leq\Delta$, as SPTGR is trivial for $\alpha>\Delta$, e.g., by sampling $\lambda(uv)\sim U(\Labels)$ for all edges.
Algorithm~\ref{alg:sptgr} handles this case first and, if $\alpha\leq\Delta$, it computes a reduced rooted tree decomposition $T$
in $2^{O(k^2)}|V(G)|^4$ time~\cite{korhonen2023treewidth} and runs Algorithms~\ref{alg:bottom-up-dag} and \ref{alg:top-down-certification} to find a feasible SPTGR realisation, if one exists. Its soundness and completeness, and its fixed-parameter tractability are established by the following theorems.

\begin{theorem}[Soundness and completeness of Algorithm~\ref{alg:sptgr}] \label{thm:top-down-certification}
Algorithm~\ref{alg:sptgr} returns a feasible SPTGR realisation if and only if one exists, and $\bot$ otherwise.
\end{theorem}

\begin{proof}
As stated above, if $\alpha>\Delta$ any labelling is valid. Suppose now that $\alpha\leq\Delta$. At the root, the exterior summary is $\mathbf M_0$. By Lemma~\ref{lem:certification-invariant}, a completed root state succeeds exactly when one of its constructions satisfies~\eqref{eq:global-certification}, and its stored records reconstruct such a realisation. These tests cover every ordered pair of distinct vertices, and Lemma~\ref{lem:bottom-up-correctness} guarantees that the root states represent every compatible global realisation.
\end{proof}

\begin{theorem}\label{thm:sptgr-fpt}
Algorithm~\ref{alg:sptgr} is FPT, with running time $2^{2^{\operatorname{poly}(k,\Delta,D)}}N^{O(1)}$.
\end{theorem}
\begin{proof}
For $\alpha>\Delta$, Algorithm~\ref{alg:sptgr} takes polynomial time. Otherwise, $\alpha\leq\Delta$, so $L\leq\Delta D$.
By Lemmas~\ref{lem:local-cost}, \ref{lem:bottom-up-state-bound}, and \ref{lem:top-down-cost}, the running time under unit-cost arithmetic is bounded by $2^{O(K)}n^{O(1)}$, since $F=2^K(L+2)^{q^2\Delta^2}$ and the remaining parameter-dependent factors are absorbed by $2^{O(K)}$. From $q=k+1$, $L=\lfloor\alpha D\rfloor$, and the definition of $K$, we have
\begin{equation}
\log_2 K = q\log_2(D+1)+2q\Delta^2\log_2(L+2)
\leq q\log_2(D+1)+2q\Delta^2\log_2(\Delta D+2).
\end{equation}
Accounting for the bit length of $\alpha$, the running time is bounded by
\begin{equation}\label{eq:time-complexity}
2^{O(K)}N^{O(1)} \leq 2^{2^{O((k+1)[\log(D+1)+\Delta^2\log(\Delta D+2)])}}N^{O(1)} \leq 2^{2^{\operatorname{poly}(k,\Delta,D)}}N^{O(1)},
\end{equation}
where the reduced tree decomposition has $n=O(|V(G)|)$ bags, and $N^{O(1)}$ absorbs both $|V(G)|^{O(1)}$ and the bit-length factor for $\alpha$. The cost of computing $T$ and the $O(nq^2)$ time to reconstruct $\lambda$ are both absorbed in~\eqref{eq:time-complexity}.
\end{proof}
\section{Conclusion and Future Work}
\label{sec:conclusion}
We presented an explicit and constructive fixed-parameter dynamic program for SPTGR over a tree decomposition of the underlying graph. By combining vertex-profile compression, interchangeability of routing summaries, and sound and complete global certification, we established a double-exponential parameter-dependent running-time bound and showed how to reconstruct a feasible temporal realisation whenever one exists.

A natural direction for future work is to extend the algorithm to multi-label periodic temporal graphs with a prescribed limit on the number of labels per edge. Investigating whether the compression and interchangeability results extend to this more general setting could lead to new parameterised algorithms for bounded-stretch realisation.

Another direction is to develop a parallel version of the algorithm with respect to the number of bags or vertices. The bottom-up building step offers opportunities for parallel computation across independent subtrees, while merging compatible routing summaries over a common interface may admit associative parallel reductions. Parallelising the top-down certification step is less straightforward, since exterior routing information depends on the selected constructions. One possibility is to reformulate certification as a bottom-up tabulation of outcomes for each state and possible exterior summary, potentially allowing both steps to be parallelised. Establishing the correctness and parallel complexity of such a formulation remains an interesting open problem.

\section*{Acknowledgements}

We used ChatGPT for mathematical brainstorming, literature discovery,
proof writing, consistency checks, language editing, and preparing
the TikZ figures. For each result, we provided our own proof sketches
and ideas, and subsequently checked and revised all mathematical
arguments, bibliographic claims, and formulations. We take full
responsibility for the manuscript.

\bibliography{bibs}

\clearpage

\appendix
\section{Full Proofs and Supporting Algorithms}
\label{sec:appendix}

\subsection{Full Proofs for Section \ref{subsec:local-generation}}

\subsubsection{Proof of Lemma~\ref{lem:local-cost}} \label{app:local-cost}
\begin{proof}
For a path of $m$ edges, the first-edge label has $\Delta$ possible values, and each of its $m-1$ waiting times has $\Delta$ possible values. By Lemma~\ref{lem:local-complete}, these choices are in bijection with the chain labellings, giving exactly $\Delta^m$ assignments. Writing $m_j=|E(P_j)|$, the edge-disjointness of the chains gives $\sum_{j=1}^{q}m_j=e$. Therefore, the number of complete local realisations is $\prod_{j=1}^{q}\Delta^{m_j}=\Delta^e$. The claimed bound follows from $e\leq\binom{k+1}{2}$.

We now bound the operations performed by the pseudocode. For a chain of $m$ edges, there are at most $1+(m-1)\Delta$ possible durations. For each duration, \textsc{GeneratePath} examines $m^\Delta$ multiplicity vectors, checking the two conditions in \eqref{eq:chain-partitions} in $O(\Delta)$ time per vector. Once an admissible vector is found, its distinct permutations can be generated successively, and recovering each assignment through \eqref{eq:recover-labels} takes $O(m)$ time. Since there are exactly $\Delta^m$ assignments, the total cost for one chain is bounded by $O\!\left(\Delta[1+(m-1)\Delta]m^\Delta+m\Delta^m \right).$

There are at most $e$ chains, each with $m\leq k$. Summing their generation costs therefore gives $O(e\Delta[1+(k-1)\Delta]k^\Delta+e\Delta^e)$. The Cartesian-product traversal additionally constructs and emits $\Delta^e$ assignments, each containing $e$ labels, at a total cost of $O(e\Delta^e)$. Including the $O(k+e)$ chain decomposition establishes \eqref{eq:bag-generation-time}.

Finally, storing the chain assignments requires at most $\sum_{j=1}^{q}m_j\Delta^{m_j} \leq e\Delta^k$ entries. The current multiplicity vector, partial assignment, and Cartesian-product traversal use $O(k+e+\Delta)$ additional space. Retaining every emitted local realisation requires a further $O(e\Delta^e)$ space, which proves the remaining claims.
\end{proof}

\subsection{Full Proofs for Section \ref{subsec:bottom-up}}
\subsubsection{Proof of Lemma~\ref{lem:phase-expansion}}
\label{app:phase-expansion}

\begin{proof}
Fix the realisation $T$ with edge labelling $\lambda$, and let $\widehat G$ be the corresponding extended, weighted static graph. We first show equality for fixed arrival phases $\ell,p$. All times are integers, and an edge labelled $a$ can be traversed precisely at times congruent to $a\pmod\Delta$.

Consider a directed path in $\widehat G$ from $(u,\ell)$ to $(v,p)$, and let its projected edge sequence be $v_0v_1,\ldots,v_{m-1}v_m$, with $v_0=u$ and $v_m=v$. Choose any initial arrival time $t_0$ with $t_0\bmod\Delta=\ell$, and traverse the edges at their earliest permissible times:
\begin{align}
t_1
&= t_0+1+\bigl((\lambda(v_0v_1)-t_0-1)\bmod\Delta\bigr),
\label{eq:expanded-first-time}\\
t_{j+1}
&= t_j+1+\bigl((\lambda(v_jv_{j+1})-(t_j+1))\bmod\Delta\bigr)
\quad(1\leq j<m).
\label{eq:expanded-next-time}
\end{align}
The arrival phase after the $j$-th traversal is $t_j\bmod\Delta=\lambda(v_{j-1}v_j)$, exactly the second coordinate of the corresponding expanded vertex. Moreover, each expanded arc contributes the waiting time until the next traversal. The total path weight therefore telescopes to
\begin{equation}
(t_1-t_0)+\sum_{j=1}^{m-1}(t_{j+1}-t_j)=t_m-t_0.
\label{eq:expanded-telescoping}
\end{equation}
Thus every expanded path yields a valid temporal walk, starting at arrival phase $\ell$ and ending at arrival phase $p$, whose elapsed duration equals the path weight. It follows that $d_T^{\ell,p}(u,v)\leq\widehat d_G((u,\ell),(v,p))$.

Conversely, consider any temporal walk from $u$ to $v$, starting at arrival time $t_0$ with phase $\ell$ and ending at arrival phase $p$. Following the same edge sequence, traversing each edge at its earliest availability (i.e., without deliberately waiting an integer multiple of $\Delta$), as in \eqref{eq:expanded-first-time}--\eqref{eq:expanded-next-time}, cannot increase the journey duration. Since the edge labels remain unchanged, so does the final arrival phase $p$. This gives a corresponding walk in $\widehat G$ with no greater weight, proving $\widehat d_G((u,\ell),(v,p))\leq d_T^{\ell,p}(u,v)$. Together with the preceding inequality, this establishes the first identity of \eqref{eq:phase-expansion-equality}.

For the second identity, the elapsed duration of any nonempty temporal walk is $t_m-t_0=(t_1-t_0-1)+(t_m-t_1+1)$, where $t_1-t_0-1\geq 0$ and $t_m-t_1+1$ is the intrinsic duration. Since the initial arrival phase is unrestricted, we may choose $t_0=t_1-1$, making the elapsed duration equal to the intrinsic duration. Moreover, any temporal walk can be reduced to a temporal path by removing cycles without increasing its intrinsic duration. Hence $\min_{\ell,p\in\Labels}d_T^{\ell,p}(u,v)=d_T(u,v)$, which, together with the first identity, proves \eqref{eq:phase-expansion-equality}. The argument also applies to any fixed labelled subgraph.
\end{proof}

\subsection{Proof of Lemma~\ref{lem:merge-exactness}}
\label{app:merge-exactness}

\begin{proof}
Assumption~\ref{ass:merge-compatibility} is necessary for the edges of $G_t^*$ to admit a consistent labelling. We establish the correctness of its two routing-summary components separately.

\noindent\textbf{Correctness of $\mathbf D_t^{\partial}$.}
By Assumptions~\ref{ass:merge-shared-vertices} and~\ref{ass:merge-interiors}, the input subgraphs can interact only through their interfaces, and no vertex of $U=B_a\cup B_b\cup B_t$ is interior to either input. Consequently, every phase-expanded walk between vertices of $U$ can be decomposed into subwalks contained in $G_a$ or $G_b$, whose endpoints belong to the corresponding input interfaces. Each subwalk can be replaced by the minimum-duration shortcut recorded in $\mathbf D_a^{\partial}$ or $\mathbf D_b^{\partial}$. Conversely, every finite shortcut corresponds to a walk in its input subgraph, and consecutive shortcuts can be concatenated at matching phases. Thus the shortest-path closure $\mathbf C$ computes exactly the minimum temporal durations between phase copies of vertices in $U$. Its restriction in~\eqref{eq:combined-routing-update} therefore gives the correct $\mathbf D_t^{\partial}$. Vertices introduced solely through $B_t$ remain isolated and introduce no additional walks.

\noindent\textbf{Correctness of $\mathbf D_t^{\mathrm{int}}$.}
We distinguish two cases: vertices that were already interior to an input subgraph and remain interior after the merge, and vertices that belonged to an input interface but become interior in $G_t^*$.

\noindent\emph{Interior to interior.} Consider $x\in V(G_a)\setminus B_a$ and $s\in B_t$. By Assumption~\ref{ass:merge-interiors}, $x$ remains interior in $G_t^*$. 
By Definition~\ref{def:interface}, every temporal walk from $x$ to $s$ must first reach some $r\in B_a$ through $G_a$, after which it may traverse either input subgraph. By the correctness of $\mathbf C$, the remaining walk is represented exactly by the corresponding entry of $\mathbf C$. Splitting at this visit and minimising over $r$ and the matching phase establishes~\eqref{eq:profile-transfer-forward}. The reverse direction follows analogously by splitting at the last visit to $B_a$ and using $\mathbf C$ for the preceding walk, establishing~\eqref{eq:profile-transfer-reverse}. Similarly, every static path from $x$ to $s$ in $G$ crosses $B_a$, establishing~\eqref{eq:profile-transfer-static}. The argument is symmetric for interior vertices of $G_b$.

\noindent\emph{Interface to interior.} Every vertex $z\in U\setminus B_t$ belongs to an input interface. To see why $z$ can be removed from the interface, consider the first edge by which a path from $z$ leaves $V(G_t^*)$. Its endpoint inside $V(G_t^*)$ must belong to $B_t$, since otherwise that edge alone would be a path from an interior vertex to the exterior avoiding $B_t$, contrary to Assumption~\ref{ass:merge-output-interface}. By the correctness of $\mathbf C$ established above, its temporal distances to and from $B_t$ are already represented exactly in $\mathbf C$. Together with the corresponding static distances $d_G$, these give its correct interior routing entries.

These two cases cover every interior vertex of $G_t^*$. Finally, truncation at $L$ preserves all relevant minima because all durations are nonnegative. Hence both $\mathbf D_t^{\partial}$ and $\mathbf D_t^{\mathrm{int}}$ are computed correctly.
\end{proof}

\subsection{Proof of Lemma~\ref{lem:bottom-up-row-compression}}
\label{app:row-compression}

\begin{proof}
Consider a state $\Sigma_a$ with interface $B_a$, where $|B_a|\leq k+1=q$. To establish the soundness of compression, let $x,z$ be two interior vertices represented by $\Sigma_a$ with identical complete rows, i.e., $\rho(x) = \rho(z)$. Consider any compatible extension of the partial realisation whose added portion $G_b$ satisfies $V(G_b)\cap V(G_a)\subseteq B_a$ and any vertex $y$ outside its represented interior. By the separator property, every path from $x$ to $y$ crosses $B_a$. Therefore,
\begin{equation}
d_G(x,y)=\min_{s\in B_a}
\{d_G(x,s)+d_G(s,y)\}.
\label{eq:row-static-separator}
\end{equation}
Since the static entries of the profiles of $x$ and
$z$ coincide, this expression gives
$d_G(x,y)=d_G(z,y)$.

Similarly, every temporal walk from $x$ to $y$
first leaves the represented interior through some
$s\in B_a$, at a ready phase $h\in\Labels$.
Decomposing the walk at this crossing gives
\begin{equation}
d_T^{\ell,p}(x,y)=
\min_{\substack{s\in B_a\\h\in\Labels}}
\{
\left.d_T^{\ell,h}(x,s; G_a)
+d_T^{h,p}(s,y)
\right\}.
\label{eq:row-temporal-separator}
\end{equation}
The first term is determined by the complete profile
of $x$, whereas the second depends only on the
extension and the interface vertex and phase.
The identical profile of $z$ therefore gives the
same minimum. Applying the corresponding argument
in the reverse direction, using the last entrance
through $B_a$, establishes
\begin{equation}
d_T^{\ell,p}(x,y)=d_T^{\ell,p}(z,y),
\qquad
d_T^{\ell,p}(y,x)=d_T^{\ell,p}(y,z),
\label{eq:equal-row-exterior-tests}
\end{equation}
up to truncation at $L$. This truncation does not
affect the argument because all durations are
nonnegative, so a term exceeding $L$ cannot
contribute to a minimum at most $L$.

Furthermore, the named-matrix closure depends only
on $\mathbf D_\partial$, not on the multiplicities
of interior profiles. Equations~\eqref{eq:profile-transfer-static}--\eqref{eq:profile-transfer-reverse}
are deterministic functions of the existing rows
and the combined closure. Hence, replacing identical
rows by one representative does not change any
subsequent routing summary or SPTGR test involving
an exterior vertex. Tests between vertices entirely
inside the represented interior remain associated
with their original constructions through the DAG
records and are handled during top-down certification.

Each complete interior profile contains
at most $q$ static distances, each taking a value in $\{0,\ldots,D\}$, and $2q\Delta^2$ phase-indexed temporal distances, each taking a value in $\{0,\ldots,L,\infty\}$ after truncation at $L=\lfloor\alpha D\rfloor$. Consequently, the number of distinct complete profiles is at most \eqref{eq:top-down-row-count} independently of the number of vertices or bags. Thus, retaining only distinct complete profiles is sound, and their number is bounded by $K$.

\end{proof}

\subsection{Proof of Lemma~\ref{lem:bottom-up-state-bound}}\label{app:bottom-up-state-bound}
\begin{proof}
Each named routing block contains at most $q^2\Delta^2$ entries, each taking a value in $\{0,\ldots,L,\infty\}$. Hence, there are at most $(L+2)^{q^2\Delta^2}$ possible named blocks. By Lemma~\ref{lem:bottom-up-row-compression}, there are at most $K$ possible complete interior profiles. Since $\mathbf D_{\mathrm{int}}$ is a set of distinct profiles, it has at most $2^K$ possible values. Their product gives $F$.

Consider a compatible pair processed by \textsc{MergeLayers}. In the bottom-up phase, the combined interface $U$ contains at most $2q$ vertices, corresponding to at most $2q\Delta$ phase copies. Computing the shortest-path closure $\mathbf C$ through Dijkstra takes $O(q^3\Delta^3)$ time.

The merged interior collection is constructed from at most $2K$ existing profiles and $2q$ input-interface vertices becoming interior. Each complete profile has $O(q\Delta^2)$ entries. Computing one transferred profile using \eqref{eq:profile-transfer-static}--\eqref{eq:profile-transfer-reverse} takes at most $O(q^3\Delta^3)$ time. Thus, closure and profile construction together require $O((K+q+1)q^3\Delta^3)$ time.

To compress the resulting interior collection, we sort its at most $2K+2q$ complete profiles lexicographically and remove consecutive duplicates. Comparing two profiles costs $O(q\Delta^2)$, so comparison sorting and deduplication take
\begin{equation}
    O((K+q+1)q\Delta^2\log(K+q+1)).
\end{equation}
The resulting ordered set of distinct profiles, together with $\mathbf D_\partial$, provides a canonical representation of the complete summary.

To apply interchangeability, we maintain each construction layer in a balanced search tree~\cite{guibas1978dichromatic}, indexed by canonical complete summaries. Since each layer contains at most $F$ states, lookup and insertion require $O(\log(F+1))$ comparisons. Each comparison examines at most $q^2\Delta^2$ named entries and $K$ complete profiles, costing at most $O((K+q+1)q^2\Delta^2)$ time. Checking shared-edge compatibility costs at most $O(q^2\Delta)$ and is absorbed by these bounds.

To combine the sorting and lookup costs, observe that, by the definitions of $K$ and $F$,
\begin{equation}
    K=(D+1)^q(L+2)^{2q\Delta^2} \geq 4^q\geq q, \qquad F\geq 2^K.
\end{equation}
Consequently,
\begin{equation}
    \log(K+q+1)\leq\log(2K+1)=O(\log K),\qquad \log(F+1)\geq K\log 2.
\end{equation}
Since $\log K=O(K)$, it follows that $\log(K+q+1)=O(\log(F+1))$. Therefore, compression, compatibility checks, and interchangeability lookup together take at most
\begin{equation}
    O((K+q+1)q^2\Delta^2\log(F+1))
\end{equation}
time per candidate pair. Adding the cost of computing $\mathbf C$ and the rows in~\eqref{eq:profile-transfer-static}--\eqref{eq:profile-transfer-reverse} gives a total running time of $O\!\left((K+q+1)[q^3\Delta^3+q^2\Delta^2\log(F+1)]\right)$
per candidate pair.

A local construction layer contains at most $\Delta^{\binom q2}$ candidate states, whereas each accumulator and completed layer contains at most $F$ states. Completing a bag therefore examines at most $\Delta^{\binom q2}F$ candidate pairs, while incorporating a completed child examines at most $F^2$. There are $n$ bag completions and $n-1$ child-to-parent updates. Computing local routing summaries requires at most $O(q^3\Delta^3)$ time per local realisation, which is absorbed by the stated bound. Summing the costs proves \eqref{eq:bottom-up-dag-time}, apart from the preprocessing and local-enumeration cost of Lemma~\ref{lem:local-cost}.

Finally, each compatible pair contributes at most one construction record containing two references to its input states. There are at most $n\Delta^{\binom q2}$ local candidates, $n\Delta^{\binom q2}F$ completion records, and $(n-1)F^2$ child-incorporation records. The number of states is no greater than the corresponding number of candidates, apart from the $O(n)$ neutral states. Thus, the total number of states and construction records satisfies \eqref{eq:bottom-up-dag-size}.

Since $F$ and $K$ depend only on $k,\Delta,D,\alpha$, the bottom-up construction is fixed-parameter tractable and polynomial in $n$.
\end{proof}

\subsection{Full Proofs for Section~\ref{subsec:top-down}}

\subsubsection{Proof of Lemma~\ref{lem:certification-invariant}}
\label{app:certify-witness}
\begin{proof}
We induct on the height of $\Sigma$ in the construction DAG. Fix a compatible exterior labelling $\lambda_{\mathbf M}$ of $\Sigma$ with routing summary $\mathbf M$. A neutral record has no local tests. For a local record with labelling $\lambda_\Sigma$, the final merge correctly evaluates its local tests under $\lambda_{\mathbf M}\cup\lambda_\Sigma$ by Lemmas~\ref{lem:merge-exactness} and~\ref{lem:bottom-up-row-compression}. These tests depend on $\lambda_{\mathbf M}$ only through $\mathbf M$, so the same local labelling works for every such exterior whenever the tests pass.

Consider a binary record with input states $\Sigma_a$ and $\Sigma_b$. Every labelling $\lambda_{\Sigma_a}$ represented by $\Sigma_a$ induces summary $\mathbf D_{\Sigma_a}$, and likewise for $\lambda_{\Sigma_b}$ and $\Sigma_b$, by Lemma~\ref{lem:bottom-up-correctness}. Any such pair agrees on shared edges because the record is compatible and the shared labels are fixed by the duration-one boundary entries, as in the proof of Lemma~\ref{lem:bottom-up-interchangeability}. By Lemma~\ref{lem:merge-exactness}, the exterior with labelling $\lambda_{\mathbf M}\cup\lambda_{\Sigma_b}$ has exactly the summary $\mathbf M_a$ used to certify $\Sigma_a$ at $B_a$. Symmetrically, the exterior with labelling $\lambda_{\mathbf M}\cup\lambda_{\Sigma_a}$ has summary $\mathbf M_b$ at $B_b$, with the output bags included as in~\eqref{eq:labelled-subgraph}.

\begin{algorithm}[t!]
\caption{Generate all realisations of a degree-2 path}
\label{alg:generate-chain}
\begin{algorithmic}[1]
\Procedure{GeneratePath}{$P=(v_0,\ldots,v_m),\Delta$}
    \State $\mathcal R\gets\varnothing$
        \Comment{Path assignments}
    \For{$d=m,\ldots,1+(m-1)\Delta$}

        \For{each $X\in\{0,\ldots,m-1\}^{\Delta}$}
            \If{$\sum_iX_i=m-1$ and
                $1+\sum_i iX_i=d$}
                \Comment{\eqref{eq:chain-partitions}}
                \For{each distinct permutation $w$
                    of the multiset specified by $X$}
                    \For{$\beta=1,\ldots,\Delta$}
                        \State Construct $\lambda_P$
                            using \eqref{eq:recover-labels} and append it to $\mathcal{R}$
                    \EndFor
                \EndFor
            \EndIf
        \EndFor
    \EndFor
    \State \Return $\mathcal R$
\EndProcedure
\end{algorithmic}
\end{algorithm}

\begin{algorithm}[H]
\caption{Merge two routing summaries}
\label{alg:merge-complete}
\begin{algorithmic}[1]
\Procedure{Merge}{$\mathbf D_a,\mathbf D_b;B_t$}
    \State $U\gets B_a\cup B_b\cup B_t$
    \State Extend $\mathbf D_a^{\partial}$ and $\mathbf D_b^{\partial}$ to $U\times\Labels$
    \Comment{Isolate absent phase copies}
    \State $\mathbf C\gets\operatorname{cl}_L\bigl(\mathbf D_a^{\partial}\oplus\mathbf D_b^{\partial}\bigr)$
    \Comment{Dijkstra, truncated at $L$}
    \State $\mathbf D_t^{\partial}\gets\mathbf C[B_t\times\Labels,B_t\times\Labels]$, $\mathbf D_t^{\mathrm{int}}\gets\varnothing$
    \For{each input summary $\mathbf D_e\in\{\mathbf D_a,\mathbf D_b\}$}
        \For{each row $r\in\mathbf D_e^{\mathrm{int}}$}
            \State Initialise a new row $r'$ indexed by $B_t$
            \For{each $s\in B_t$}
                \State Compute the static entry of $r'$ using \eqref{eq:profile-transfer-static} with $B_e$
                \For{each $\ell,p\in\Labels$}
                    \State Compute \eqref{eq:profile-transfer-forward} and \eqref{eq:profile-transfer-reverse} \Comment{Use $B_e,G_e$}
                \EndFor
            \EndFor
            \State Add $r'$ to $\mathbf D_t^{\mathrm{int}}$
        \EndFor
    \EndFor
    \For{each actual input-interface vertex $z\in U\setminus B_t$}
        \State Initialise a new row $r'$ indexed by $B_t$
        \For{each $s\in B_t$}
            \State Set the static entry to $d_G(z,s)$
            \For{each $\ell,p\in\Labels$}
                \State Set forward and reverse entries to $\mathbf C[(z,\ell),(s,p)]$ and $\mathbf C[(s,\ell),(z,p)]$
            \EndFor
        \EndFor
        \State Add $r'$ to $\mathbf D_t^{\mathrm{int}}$
    \EndFor
    \State Sort the rows of $\mathbf D_t^{\mathrm{int}}$ lexicographically and remove duplicates
    \Comment{Lemma~\ref{lem:bottom-up-row-compression}}
    \State \Return $\mathbf D_t=(\mathbf D_t^{\partial},\mathbf D_t^{\mathrm{int}})$

\EndProcedure
\end{algorithmic}
\end{algorithm}

If both child calls succeed, let $\lambda_{\Sigma_a}$ and $\lambda_{\Sigma_b}$ be the labellings induced by their reconstructed constructions. By induction, the construction for $\Sigma_a$ passes its tests with exterior labelling $\lambda_{\mathbf M}\cup\lambda_{\Sigma_b}$, and the construction for $\Sigma_b$ passes its tests with exterior labelling $\lambda_{\mathbf M}\cup\lambda_{\Sigma_a}$. Thus both pass under the same labelling $\lambda_{\mathbf M}\cup\lambda_\Sigma$, where $\lambda_\Sigma=\lambda_{\Sigma_a}\cup\lambda_{\Sigma_b}$. The same constructions work for every compatible exterior labelling with summary $\mathbf M$, since the selected record gives the same two child keys for every such labelling.

Conversely, suppose a construction of $\Sigma$ induces a labelling $\lambda_\Sigma$ and passes all its tests under $\lambda_{\mathbf M}\cup\lambda_\Sigma$. At its binary record, both child constructions therefore pass their tests under that same labelling. By induction, both child calls for that record succeed. Since \textsc{Certify} examines the construction records until one succeeds, this proves the invariant.
\end{proof}

\subsubsection{Proof of Lemma~\ref{lem:top-down-cost}}\label{app:top-down-cost}
\begin{proof}
For a fixed state $\Sigma$, its interface has at most $q$ vertices, so $\mathbf M_\partial$ has at most $q^2\Delta^2$ entries, each in $\{0,\ldots,L,\infty\}$. There are therefore at most $(L+2)^{q^2\Delta^2}$ possible named blocks. The exterior interior component is a subset of the at most $K$ distinct complete rows counted in Lemma~\ref{lem:bottom-up-row-compression}, and hence has at most $2^K$ possibilities. Their product is $F$.

Memoisation uses the key $(\Sigma,\mathbf M)$, so each state is evaluated for at most $F$ exterior summaries. Across the $R$ states and construction records in the bottom-up DAG, there are at most $O(RF)$ record--context evaluations. At a binary record, evaluating its two input contexts requires at most two calls to \textsc{Merge}; the combined phase-expanded interface contains at most $2q\Delta$ copies. By the per-merge analysis in the proof of Lemma~\ref{lem:bottom-up-state-bound}, these computations, including row transfer and canonicalisation, cost at most
\begin{equation}
    O\!\left((K+q+1) \left[q^3\Delta^3+q^2\Delta^2\log(F+1)\right]\right)
\end{equation}
per record. At a local record, the final \textsc{Merge} between the local state and its exterior has the same per-merge complexity. The subsequent phase minimisation and SPTGR tests over at most $O(q^2+Kq)$ ordered pairs are absorbed by this bound. Neutral records take constant time. Multiplying by $O(RF)$ gives
\eqref{eq:top-down-total-time}.
\end{proof} 

\begin{algorithm}[H]
\caption{Merge two construction layers}
\label{alg:bottom-up}
\begin{algorithmic}[1]
\Procedure{MergeLayers}{$\mathcal S_1,\mathcal S_2;B_t$}
    \State $\mathcal S\gets\varnothing$
    \Comment{New construction layer}
    \For{each $\Sigma_a\in\mathcal S_1$}
        \For{each $\Sigma_b\in\mathcal S_2$}
            \If{all shared physical edges have matching labels}
                \State $\mathbf D_t\gets\Call{Merge}{\mathbf D_{\Sigma_a},\mathbf D_{\Sigma_b};B_t}$
                \If{$\exists\,\Sigma\in\mathcal S:\mathbf D_\Sigma=\mathbf D_t$}
                    \State Select that state $\Sigma$
                    \Comment{Interchangeability}
                \Else
                    \State Create state $\Sigma$ with $\mathbf D_\Sigma=\mathbf D_t$, $\tau_\Sigma=\varnothing$, and the output layer type
                    \State $\mathcal S\gets\mathcal S\cup\{\Sigma\}$
                \EndIf
                \State $\tau_\Sigma\gets\tau_\Sigma\cup\{(\mathbf D_{\Sigma_a},\mathbf D_{\Sigma_b})\}$
                \Comment{Preserve construction pointers}
            \EndIf
        \EndFor
    \EndFor
    \State \Return $\mathcal S$
\EndProcedure
\end{algorithmic}
\end{algorithm}

\subsection{Supporting Algorithms}
\label{app:algorithms}

This appendix provides all procedures that are required by the algorithms in the main paper. 

Algorithm~\ref{alg:generate-chain} is used by Algorithm~\ref{alg:local-generation} to generate all labellings of a degree-2 path by enumerating feasible waiting-time sequences and reconstructing their corresponding labellings. 

Algorithm~\ref{alg:merge-complete} illustrates all steps to perform the \textsc{Merge} operation described in Section~\ref{subsubsec:description_of_dag} and used in both Algorithm~\ref{alg:bottom-up-dag} (within \textsc{MergeLayers} in Algorithm~\ref{alg:bottom-up}) and in Algorithm~\ref{alg:top-down-certification}.

\end{document}